\documentclass[10pt]{asme2ej}

\usepackage{amsmath}
\usepackage[font=small]{caption}
\usepackage{xcolor}
\usepackage{subcaption}
\usepackage{longtable,tabularx}
\usepackage{multirow}

\usepackage{graphicx} 
\usepackage{epsfig}
\usepackage{fancyhdr}
\usepackage{setspace}
\usepackage[hyphens]{url}
\usepackage{commath}
\usepackage[numbers]{natbib}
\usepackage{upgreek}
\usepackage{hyperref}
\hypersetup{
    colorlinks = true,
    urlcolor   = blue,
    citecolor  = black,
}

\newcommand{\citetnum}[2]{#2~\cite{#1}}

\newcommand{\twoauthor}[2]{%
  \begin{minipage}[t]{0.46\textwidth}
    \centering
    \textbf{#1}\\
    \small #2
  \end{minipage}%
}

\newcommand{\authorrow}[4]{%
  \noindent
  \twoauthor{#1}{#2}%
  \hfill
  \twoauthor{#3}{#4}%
  \par\vspace{1.5em}
}

\newcommand{\singleauthor}[2]{%
  \begin{center}
    \twoauthor{#1}{#2}
  \end{center}
}

\title{Experiments on the dynamics of reattaching jets}
\begin{document}

\maketitle
\authorrow
  {Chris J. Nicholls}
  {Senior Research Associate\\
   Oxford Thermofluids Institute\\
   Department of Engineering Science\\
   University of Oxford\\
   Oxford, UK\\
   Email: christopher.nicholls@eng.ox.ac.uk}
  {Brian M. T. Tang}
  {Senior Research Associate\\
   Oxford Thermofluids Institute\\
   Department of Engineering Science\\
   University of Oxford\\
   Oxford, UK}

\authorrow
  {Yen Li Yeap}
  {DPhil Candidate\\
   Oxford Thermofluids Institute\\
   Department of Engineering Science\\
   University of Oxford\\
   Oxford, UK}
  {Kharthik Chakravarthy}
  {Former Post-Doctoral Research Assistant\\
   Department of Engineering Science\\
   University of Oxford\\
   Oxford, UK}

\authorrow
  {James Turner}
  {Former Post-Doctoral Research Assistant\\
   Oxford Thermofluids Institute\\
   Department of Engineering Science\\
   University of Oxford\\
   Oxford, UK}
  {Ben A. O. Williams}
  {Associate Professor of Engineering Science\\
   Department of Engineering Science\\
   University of Oxford\\
   Oxford, UK}

\singleauthor
  {Marko Bacic}
  {Professor of Engineering Science\\
   Oxford Thermofluids Institute\\
   Department of Engineering Science\\
   University of Oxford\\
   Oxford, UK\\
   Seconded part-time to OTI from Rolls-Royce plc}
   
\vspace{1cm}
%

\begin{abstract}
An experimental validation of a previously developed analytical model of the dynamics of a reattaching jet is presented. The model, developed to facilitate the design and control of fluidic devices, is based on an unsteady jet curvature equation coupled to the pressure dynamics of the recirculation bubbles on either side of the jet. Acoustic excitation is represented by a time-varying jet spread parameter. Particle image velocimetry (PIV) measurements support the use of the G\"{o}rtler velocity profile, with a fitted spread parameter of $\sigma=10.6$ for the unexcited jet, consistent with values reported in the literature for reattaching jets. Phase-averaged measurements reveal a transverse flapping motion under acoustic excitation, with stronger vortex roll-up on the unattached side of the jet, supporting the use of a differential spread parameter to represent the effect of excitation. Despite substantial spatial variation in the local time-averaged jet curvature, static pressure measurements support the spatially-constant literature-derived radius of curvature used to establish the model operating points. The jet frequency response to amplitude-modulated acoustic excitation is determined using time-resolved pressure measurements at a range of mass flow rates. The model captures the approximately linear increase in roll-off frequency with mass flow rate, corresponding to a nozzle-width-based Strouhal number of approximately $0.032$. The agreement achieved using literature-supported values of the jet spread parameter and radius of curvature demonstrates the ability of the model to predict the characteristic time scale of reattaching jet dynamics without prior experimental characterisation of the device.
\end{abstract}
\maketitle                  
%
%
%
%
%
%
%
%
%
%
%
%
%
%
%
%
%
%
%
%
%
%
%
%
%
\section*{Nomenclature}

{\renewcommand{\arraystretch}{1.0}
\noindent\begin{tabular}{lp{6.25cm}}%
	%
\multicolumn{2}{l}{\textbf{Latin}}\\
$b$		 & Nozzle width\\
$d$		 & Channel depth\\
$D$		 & Attachment wall setback distance\\
$f(\theta)$ & Volume of attached side bubble ($f(\theta) = V_\text{B1}$)\\
$f_\text{c}$ & Carrier tone frequency\\
$f_\text{m}$ & Modulating tone frequency\\
$g(\theta)$ & Radius of jet curvature ($g(\theta) = R$)\\
$g_\text{c}(t)$ & Carrier tone signal\\
$g_\text{ex}(t)$ & Excitation signal to drive audio amplifier\\
$g_\text{m}(t)$ & Modulation signal\\
$J$		 & Nominal jet inlet momentum flux per unit depth\\
$\bar{J}$ & Inflated jet momentum integrated across nozzle exit\\
$\dot{m}$ & Mass flow rate\\
$M_\text{m}$ & Molar mass\\
$p_\text{B1}$ & Attached side bubble pressure\\
$p_\text{B2}$ & Unattached side bubble pressure\\
${\Delta}p$ & Pressure difference across jet, $p_\text{B1}$ - $p_\text{B2}$\\
${\Delta}p_\text{dyn}$ & Change in dynamic pressure inferred from PIV velocity at downstream probe location\\
$R$ & Radius of jet curvature ($R = g(\theta)$)\\
$R_0$ & Universal gas constant\\
$s$ & Distance along jet centreline from nozzle orifice\\
$s_0$ & Distance from virtual origin to nozzle orifice\\
$St_b$ & Strouhal number referenced to nozzle width, $St_b = fb/U$\\
$T$ & Temperature\\
$u(t)$ & Input signal for system identification\\
$U$ & Bulk nozzle velocity\\
$V_\text{B1}$ & Attached side bubble volume ($V_\text{B1} = f(\theta))$\\
$V_\text{B2}$ & Unattached side bubble volume
\end{tabular}}
%
%
\hfill
{\renewcommand{\arraystretch}{1.0}
\noindent\begin{tabular}{lp{6.25cm}}
\multicolumn{2}{l}{$\left.\right.$}\\
%
$V_\text{const}$ & Constant volume shared by $V_\text{B1}$ and $V_\text{B2}$\\
$x$ & Streamwise distance along axis of nozzle\\
$y$ & Cross-stream coordinate, perpendicular to jet centreline to point in velocity profile\\
$z$ & Coordinate perpendicular to nozzle axis\\
$z_\text{c}$ & Transverse position of the time-averaged jet centreline \\
\multicolumn{2}{l}{\textbf{Greek}}\\
$\alpha$ & Divergence half-angle of channel\\
$\gamma$ & Coefficient of $\ddot{R}$ in JCE\\
$\zeta$ & Coefficient of $\dot{R}$ in JCE\\
$\eta$  & Non-dimensional distance normal to jet centreline $\left(\eta = \frac{{\sigma}y}{s + s_0}\right)$\\
$\theta$ & Swept angle of the jet\\
$\kappa$ & Shape factor\\
$\mathcal{K}$ & Local signed curvature of the jet centreline \\
$\xi$ & Mass flow inflation constant\\
$\rho$ & Density of jet\\
$\sigma$ & Jet spread parameter\\
$\sigma_\text{AS}$ & $\sigma$ on attached side\\
$\sigma_\text{US}$ & $\sigma$ on unattached side\\
$\sigma_{\sim}$ & Time-varying component of $\sigma$\\
\multicolumn{2}{l}{\textbf{Abbreviations}}\\
AM & Amplitude modulation\\
AR & Aspect ratio, $d/b$\\
AS & Attached side\\
CStL & Central streamline (jet centreline)\\
DEHS & Diethylhexyl sebacate\\
JCE & Jet curvature equation\\
LAFPA & Localised arc filament plasma actuator\\
PIV & Particle image velocimetry\\
StL1 & Streamline 1\\
StL2 & Streamline 2\\
US & Unattached side
\end{tabular}}

%
%
%
%
%
%
\section{Introduction}
\label{sec:introduction}
This paper details an experimental validation study of the analytical model developed in \cite{nicholls2023analytical}. The model describes the dynamic behaviour of a reattaching jet, which is the canonical element of fluidic devices based on the Coand\u{a} effect \cite{henri1936device}.
Fluidic valves have the potential to unlock flow control solutions to problems in the control of both external aerodynamics \cite{montoro2023darpa, warsop2018fluidic} and internal flow systems \cite{hambidge2023investigation, bae2005active}.
While traditional Coand\u{a}-based fluidic valves are typically binary, such that the control is either on or off, a wide range of practical problems require continuous modulation of the flow to control separation \cite{pinier2007proportional, shahrabi2019control}, mixing \cite{kamran2015unsteady, depurumohan2015vortex, parekh1996innovative} and lift \cite{radespiel2016active, warsop2018fluidic}, among others.
Continuous modulation of the jet position inside a fluidic valve has been demonstrated in closed-loop control \cite{nicholls2020closed}. However, the experimentally identified black-box model used for controller design offers limited insight into the physical mechanisms governing the jet dynamics and their dependence on the flow conditions and valve geometry. An analytical model that captures the principal dynamics of the reattaching jet would allow the achievable response bandwidth of a fluidic device to be estimated during the design process, as well as informing the design of its controller.

Numerous studies of reattaching jets were published during the period of enthusiasm for fluidic devices in the 1960s and 1970s. Early analytical work in this area includes that of \citetnum{bourque1960reattachment}{Bourque \& Newman} and \citetnum{sawyer1960flow}{Sawyer}. These authors established through dimensional analysis that the important geometric parameters in determining the jet reattachment point are the wall setback distance and incline angle. \citetnum{bourque1960reattachment}{Bourque \& Newman} used a momentum balance at the point where the jet strikes the wall to resolve the quantity of flow in each direction parallel to the wall. Both \citetnum{bourque1960reattachment}{Bourque \& Newman} and \citetnum{sawyer1960flow}{Sawyer} used the G\"{o}rtler velocity profile for a plane turbulent jet, which has the advantage of allowing simple analytical integration. The G\"{o}rtler profile only becomes valid sufficiently far downstream of the jet nozzle orifice that the large-scale turbulent structures in the shear layer have broken down into smaller-scale turbulence \cite{gortler1942berechnung}. \citetnum{sawyer1963two}{Sawyer} accounted for this in a later paper by using an alternative profile for the potential core region of the jet, which was then matched to the G\"{o}rtler profile.

Early studies of the dynamics of reattaching jets were largely concerned with the transient switching behaviour of fluidic devices controlled by a secondary flow injected into the recirculation bubble \cite{muller1964study, lush1967investigation, lush1968theoretical}. A key assumption, which has been used in almost all steady-state \cite{bourque1960reattachment, sawyer1960flow, levin1962fluid, chang1978dynamic} and dynamic \cite{lush1967investigation, lush1968theoretical, chang1978dynamic, goto1972analytical, epstein1971theoretical} modelling efforts, is that the relationship between the jet curvature, momentum flux and transverse pressure difference is governed by the steady-state Euler equation. In the context of a dynamic model, this quasi-steady jet assumption implies that the jet curvature responds instantaneously to changes in the transverse pressure difference. \citetnum{kirshner2012design}{Kirshner \& Katz} suggested that this assumption was the largest contributor to inaccuracy in previous models.

In contrast to these earlier studies, the focus of the model developed in \cite{nicholls2023analytical} is on the dynamics of the jet position while the jet remains attached to a given wall. These dynamics are of particular relevance to fluidic devices in which continuous modulation of the flow is required. A central contribution of that work was the derivation of an unsteady jet curvature equation that removes the need for the quasi-steady jet assumption. This equation was coupled to a model of the recirculation bubble pressure dynamics, incorporating an alternative formulation of the momentum balance at the jet attachment point. Analysis of the resulting model predicted an approximately linear dependence of the bandwidth of the jet response on the nozzle velocity. Experimental validation of this prediction, and of the modelling assumptions on which it is based, is the subject of the present paper.

Acoustic excitation is a means of controlling fluidic devices developed recently \cite{mair2019dynamics, mair2021fluidi, mair2021fluidii, nicholls2020closed, nicholls2023fluidic}. It can enhance jet spreading through the formation of large-scale coherent structures in the shear layer \cite{crow1971orderly, zaman1980vortex, davitian2010strategic}. Exciting a reattaching jet from the unattached side has been shown to cause a biased increase in the entrainment rate, such that the entrainment and spreading are increased to a greater degree on the unattached side \cite{mair2019dynamics}. Varying the amplitude of the excitation at a modulation frequency results in a variation in the jet spreading at the same frequency, a property observed by \citetnum{wiltse1993manipulation}{Wiltse \& Glezer} termed shear layer demodulation. Use is made of this property in the present study to perturb the jet dynamically with an amplitude-modulated signal driving a loudspeaker. While the chosen actuation method is acoustic in the present study, the core of the model developed in \cite{nicholls2023analytical} can be extended to other control methods.

The present study assesses the model at two levels: the validity of the assumptions underlying its formulation, and its ability to predict the bulk jet dynamics. Particle image velocimetry (PIV) is used to assess the assumed jet velocity profile and centreline geometry, and to investigate the physical mechanisms through which acoustic excitation influences the jet spreading and position. Static pressure measurements are used to assess the operating points adopted for model linearisation. The jet is then perturbed dynamically using amplitude-modulated acoustic excitation, and its experimentally determined frequency response is compared with the model predictions over a range of mass flow rates. Particular emphasis is placed on the characteristic roll-off frequency of the response, which provides a measure of the timescale of the bulk jet dynamics.

An overview of the analytical model is given in {\S}\ref{sec:Reattaching jet dynamics}, followed by a description of the experimental setup in {\S}\ref{sec:experimental setup for model validation}. The results from the PIV experiments are presented in {\S}\ref{sec:PIV results}, and the experimentally determined dynamic jet responses based on time-resolved pressure measurements are presented in {\S}\ref{sec:Pitot probe results}. {\S}\ref{sec:Discussion} contains a discussion of the results, and conclusions are drawn in {\S}\ref{sec:summary}.
\section{Reattaching jet dynamics}
\label{sec:Reattaching jet dynamics}
\begin{figure}
\centering
\includegraphics[width=0.45\textwidth]{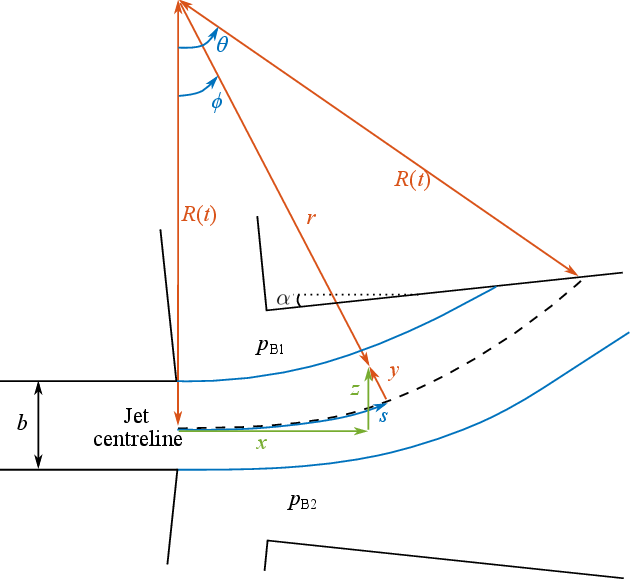}
\caption{\label{fig:device diagram derive jet deflection equation}Attached jet basic geometry, reproduced from \cite{nicholls2023analytical}.}
\end{figure}

\begin{figure*}
\centering
\includegraphics[width=0.8\textwidth]{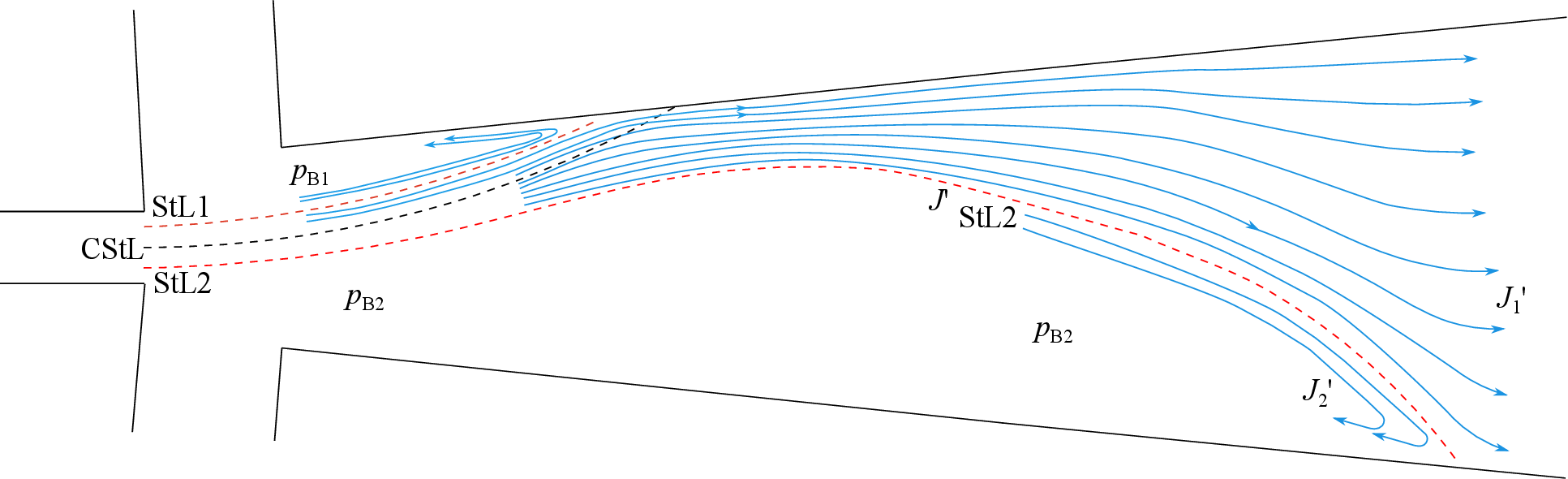}
\caption{\label{fig:unattached side drawing}Complete flow field, showing the recirculation bubbles on either side of the jet. The streamlines `StL1' and `StL2' separate the flow that recirculates into the attached and unattached side bubbles, respectively, from that which continues downstream. Reproduced from \cite{nicholls2023analytical}.}
\end{figure*}

This section provides an summary of the analytical model developed in \cite{nicholls2023analytical}. The model describes the bulk dynamics of a reattaching jet in the geometry shown in Figures \ref{fig:device diagram derive jet deflection equation} and \ref{fig:unattached side drawing}. The jet issues from a nozzle of width $b$ into a channel with walls inclined at an angle $\alpha$ to the nozzle axis and set back by a distance $D$. Entrainment of fluid from the confined region between the jet and the adjacent wall reduces the pressure in this region, causing the jet to bend towards and eventually attach to the wall. A portion of the jet flow is recirculated into the resulting separation bubble, such that the entrained and recirculated mass flow rates are equal in the steady state. The model also accounts for the flow on the unattached side of the jet, where a second, larger recirculation bubble is assumed to form as the jet spreads across the channel (Fig.~\ref{fig:unattached side drawing}).
The objective of the model is to describe the dynamics of the bulk jet position, rather than the spatially resolved dynamics of the flow field. To this end, the jet centreline is assumed to follow a circular arc of time-varying radius, $R(t)$, and the regions on either side of the jet are represented as lumped volumes with spatially uniform pressures, $p_\text{B1}$ and $p_\text{B2}$. For a given device geometry, the jet position can be described by the swept angle of the jet, $\theta$, which is related geometrically to the radius of curvature by $R = g(\theta)$.
\subsection{Jet curvature and velocity profile}
The motion of the jet is driven by the pressure difference across it, $\Delta p = p_\text{B1} - p_\text{B2}$. Previous dynamic models of reattaching jets have generally assumed that the jet responds in a quasi-steady manner to changes in this pressure difference, such that the steady-state jet curvature equation (\ref{eq:steady state Euler equation}) holds throughout the transient. The jet curvature equation, derived from the Euler equation, is given by
\begin{equation}
-\frac{J}{R} = \Delta p,
\label{eq:steady state Euler equation}
\end{equation}
where $J$ is the jet momentum flux per unit depth. While this approach permits the dynamics of the recirculation bubble pressures to be modelled, it neglects the dynamics of the jet motion in response to changes in these pressures.
A central contribution of \cite{nicholls2023analytical} was the derivation of an unsteady jet curvature equation from the radial Navier--Stokes momentum equation,
\begin{equation}
\gamma\ddot{R} + \kappa\zeta\dot{R} - \frac{\bar{J}}{\rho R} = \frac{\Delta p}{\rho},
\label{eq:unsteady jet curvature}
\end{equation}
where $\gamma$ and $\zeta$ are coefficients determined from the jet velocity profile and geometry, $\rho$ is the jet density, and $\bar{J}$ is the momentum flux per unit depth obtained by integrating the assumed velocity profile across the nozzle exit. The shape factor, $\kappa$, was introduced to account for uncertainty in the transverse velocity profile, to which the coefficient of the damping term is sensitive. Equation (\ref{eq:unsteady jet curvature}) introduces second-order dynamics into the relationship between the transverse pressure difference and the jet position, thereby removing the need for the quasi-steady jet assumption.
The jet velocity field is described using the G\"{o}rtler profile for a plane turbulent jet \cite{gortler1942berechnung}, for which the streamwise velocity is given by
\begin{equation}
u(s,y) = \frac{1}{2}\sqrt{\frac{3\xi^2 J\sigma}{\rho(s+s_0)}}\operatorname{sech}^2\left(\frac{\sigma y}{s+s_0}\right),
\label{eq:Gortler streamwise velocity profile}
\end{equation}
where $J = \dot{m}^2/(\rho b d^2)$ is the nominal jet momentum flux per unit depth, $\dot{m}$ is the nozzle mass flow rate and $d$ is the channel depth. The coordinates $(s,y)$ describe a point in the velocity profile along and normal to the jet centreline, respectively (Fig.\,\ref{fig:device diagram derive jet deflection equation}), while $(x,z)$ are parallel and perpendicular to the nozzle axis.
Entrainment is inherent to the G\"{o}rtler profile, which describes a jet originating from a point of zero width and mass flow rate (the virtual origin) and spreading out with increasing mass flow rate. The distance between the virtual origin and the nozzle orifice is denoted by $s_0$, with $s_0=0.46\sigma b$ and $\xi=1.07$ as defined in \cite{nicholls2023analytical}.
The jet spread parameter, $\sigma$, determines the rate at which the jet width increases with streamwise distance, with smaller values of $\sigma$ corresponding to greater spreading and entrainment. The use of the G\"{o}rtler profile allows the entrained and recirculated mass flow rates, and the associated momentum fluxes, to be determined analytically by integration of the velocity profile.
\subsection{Recirculation bubble dynamics}
The pressures in the recirculation bubbles are determined by the mass of fluid contained within them and their respective volumes through the ideal gas law. Taking the time derivative of the ideal gas law at constant temperature gives the pressure dynamics of each bubble as
\begin{equation}
\dot{p}_{\text{B}i} = \frac{1}{V_{\text{B}i}}\left[\frac{R_0 T}{M_\text{m}}\left(\dot{m}_{\text{r}i}-\dot{m}_{\text{e}i}\right)-p_{\text{B}i}\dot{V}_{\text{B}i}\right],
\label{eq:general bubble pressure dynamics}
\end{equation}
where $i=1$ and $i=2$ denote the attached and unattached side bubbles, respectively, $\dot{m}_{\text{r}i}$ and $\dot{m}_{\text{e}i}$ are the recirculated and entrained mass flow rates, $R_0$ is the universal gas constant, $T$ is the temperature, and $M_\text{m}$ is the molar mass of the gas. The bubble volumes depend on the jet position, with the attached side bubble volume determined geometrically from the swept angle, $V_\text{B1} = f(\theta)$. The two bubbles are assumed to share a constant volume, $V_\text{const}$, such that $V_\text{B2} = V_\text{const} - V_\text{B1}$.
The entrained mass flow rates are determined from the G\"{o}rtler velocity profile, while the recirculated mass flow rates are resolved by applying momentum balances to control volumes around the attachment points on either side of the jet. These momentum balances determine the positions of the streamlines StL1 and StL2, shown as red dashed lines in Fig.\,\ref{fig:unattached side drawing}, which separate the portions of the flow that recirculate into the respective bubbles from those that continue downstream.
An important feature of the momentum balances developed in \cite{nicholls2023analytical} is that they account for the action of the bubble pressures in drawing fluid back into the recirculation bubbles. This is in contrast to the traditional attachment point theory, in which the division of momentum at the attachment point is determined solely by the angle at which the jet strikes the wall. Accounting for the contribution of the bubble pressure to the momentum balance was shown in \cite{nicholls2023analytical} to be necessary to reproduce the observed weakening of jet attachment under acoustic excitation.
The bubble pressure equations and the unsteady jet curvature equation therefore form a coupled dynamic system. Changes in the bubble pressures cause the jet to move, while changes in the jet position modify the bubble volumes, the lengths over which entrainment occurs and the division of flow at the attachment points. These effects in turn influence the bubble pressures.
\subsection{Modelling the acoustic excitation}
Acoustic excitation of a reattaching jet from the unattached side has been shown to produce a biased increase in entrainment, with the enhancement being greater on the unattached side \cite{mair2019dynamics}. This reduces the magnitude of the transverse pressure difference across the jet and consequently weakens its attachment to the wall.
To represent this effect, different spread parameters, $\sigma_\text{AS}$ and $\sigma_\text{US}$, are used in the expressions for the entrained and recirculated mass flow rates on the attached and unattached sides of the jet, respectively. The dynamic effect of the acoustic excitation is modelled by introducing a time-varying component, $\sigma_\sim$, to the unattached side spread parameter, such that it becomes $\sigma_\text{US}+\sigma_\sim$. This allows the bulk jet response to variations in the amplitude of the acoustic excitation to be modelled without explicitly resolving the shear layer dynamics at the acoustic forcing frequency.
\subsection{Linearisation and model predictions}
The resulting model consists of a set of coupled nonlinear differential equations with associated algebraic constraints, the full derivation of which is given in \cite{nicholls2023analytical}. The four system states are the swept angle of the jet, $\theta$, its time derivative, $\dot{\theta}$, and the two bubble pressures, $p_\text{B1}$ and $p_\text{B2}$. The model was linearised about equilibrium operating points to give a fourth-order state-space system of the form
\begin{align}
\dot{\boldsymbol{x}} &= \boldsymbol{A}\boldsymbol{x} + \boldsymbol{B}u,
\label{eq:state equation linearised model}\\
y &= \boldsymbol{C}\boldsymbol{x},
\label{eq:output equation linearised model}
\end{align}
where $\boldsymbol{x}$ represents perturbations in the four system states about their equilibrium values. The system input is the time-varying component of the jet spread parameter, $u = \sigma_\sim$, and the output, $y$, is the perturbation in the swept angle of the jet, $\theta$.
The operating points for linearisation were established using estimates of the steady-state radius of curvature obtained from data in the literature. A Monte Carlo analysis was conducted to assess the sensitivity of the predicted frequency responses to uncertainty in the radius of curvature and other intrinsic model parameters. A principal result of \cite{nicholls2023analytical} was the prediction that the characteristic roll-off frequency of the jet response depends approximately linearly on the nozzle velocity. Analysis of the linearised systems revealed that the dominant dynamics were associated with the unsteady jet curvature equation rather than the bubble pressure equations, highlighting the importance of accounting for the dynamics of the jet motion itself.
%
%
%
\section{Experimental setup}
\label{sec:experimental setup for model validation}
\begin{figure*}[t]
\centering
	%
	\begin{subfigure}{0.4\textwidth}
	\centering
	\includegraphics[width=\textwidth]{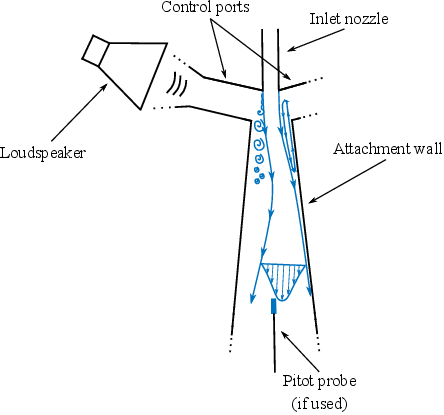}
	\caption{\label{fig:measurement locations modelling experiments}Reattaching jet, forced from the unattached side. Reproduced from Nicholls \textit{et al.}\,\cite{nicholls2023shear}.}
	\end{subfigure}
	\hspace{1em}
	\begin{subfigure}{0.4\textwidth}
	\centering
	\includegraphics[width=\textwidth]{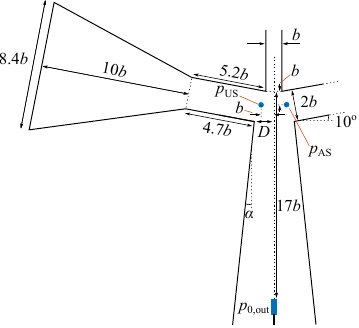}
	\caption{\label{fig:device dimensions modelling experiments}Device dimensions. Note that $D = 1.3b$, $\alpha = 6^{\text{o}}$, $b = 5$\,mm. The measurements $p_\text{AS}$ and $p_\text{US}$ are static pressures, $p_\text{0,out}$ is a total pressure. Reproduced from Nicholls \textit{et al.}\,\cite{nicholls2023shear}.}
	\end{subfigure}
	\begin{subfigure}{0.4\textwidth}
	\centering
	\includegraphics[width=\textwidth]{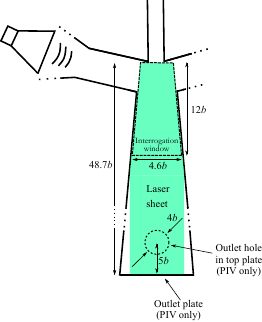}
	\caption{\label{fig:diverging channel PIV setup}Setup for PIV experiments. Reproduced from Nicholls \textit{et al.}\,\cite{nicholls2023reattaching}.}
	\end{subfigure}
	\caption{\label{fig:Diverging channel device}Diverging channel used in validation experiments.}
\end{figure*}

The canonical, diverging channel used in this validation study is shown in Fig.\,\ref{fig:Diverging channel device}.
The inlet nozzle has a width of $b=5$\,mm and the channel has a depth of $d=3b$.
The channel terminates with a slot to atmospheric conditions $48.7$ nozzle widths downstream of the nozzle orifice.

The unattached side control port channel is terminated with a loudspeaker ($60$\,W Visaton SC 5).
Each control port channel is a straight, rectangular channel, which is then lofted to a larger, circular cross-section to match the loudspeaker.
The loudspeaker is driven via a $40$\,W power amplifier (Kemo Electronic M034N).
\subsection{Time-resolved pressure measurement experiments}
In the experiments using time-resolved pressure measurements ({\S}\ref{sec:Pitot probe results}), air is supplied by a $100$\,psig laboratory ring main via a mass flow controller (Alicat MC 0--40\,g/s) upstream of the test section. The uncertainty in the mass flow rate ranges from $\pm 2.0$\% to $\pm 3.0$\%, depending on the flow rate used.
In these experiments, there are static pressure measurements located $b$ downstream of the inlet orifice and ${\pm}b$ from the device centreline ($p_\text{AS}$ and $p_\text{US}$) and a total pressure probe on the central axis of the device, $17b$ downstream of the inlet orifice ($p_\text{0,out}$).
The pressure transducers used for steady measurements are Sensortechnics HCX-series devices of various sizes, while a Kulite XCQ-series pressure transducer is used to measure the total pressure on the device centreline when the jet is perturbed dynamically.
The sampling rate for pressure measurements is $f_\text{s} = 10$\,kHz.
In these experiments, the control port on the side to which the jet is attached is terminated with a second loudspeaker ($60$\,W Visaton SC 5) to make the channel symmetric. Note that this attached side loudspeaker is not used in this paper.
\subsection{PIV experiments}
When used with PIV measurements ({\S}\ref{sec:PIV results}) , the outlet slot is covered with a plate and the flow exits to an exhaust system via a hole $4$ nozzle widths in diameter in the top plate of the test section, centred $5$ nozzle widths upstream of the exit plane. The plate and hole are shown in Fig.\,\ref{fig:diverging channel PIV setup}, along with the position of the laser sheet. In the PIV experiments, the control port on the side to which the jet is attached is terminated with a blanking plate.
The flow is seeded with diethylhexyl sebacate (DEHS) using a LaVision aerosol generator. The droplet size ranges between $0.1\,\upmu$m and $1\,\upmu$m.
Air is supplied by a $100$\,psig laboratory ring main via a mass flow controller (Omega FMA-2612A,  0--10\,g/s) upstream of the test section. A second mass flow controller (Omega FMA-2612A) is used to control the particle density and flow rate via a bypass route. The uncertainty in the mass flow rate has a combined value of $\pm 3.35$\% for the PIV experiments, for which $\dot{m} = 1.7 \pm 0.057$\,g/s.

The light sheet from a dual-head Nd:YAG New Wave Gemini PIV 200-15 laser that produces a beam at $532$\,nm with $14$\,mJ per pulse is used to obtain the velocity vector field
from the nozzle orifice to around $12$ nozzle widths downstream.
The laser is passed through a cylindrical and a spherical lens of focal length $90$\,mm and $350$\,mm, respectively, to form it into a sheet less than $0.5$\,mm thick and more than $4.6$ nozzle widths wide. Image pairs are acquired using a charge-coupled device (CCD) camera (Bobcat B1621M) with a fixed inter-frame time of $200\,$ns. A calibration grid is used to set the focus, correct for optical distortion, and scale the vector units to m/s.

\begin{figure}
\centering
\includegraphics[width=0.75\textwidth]{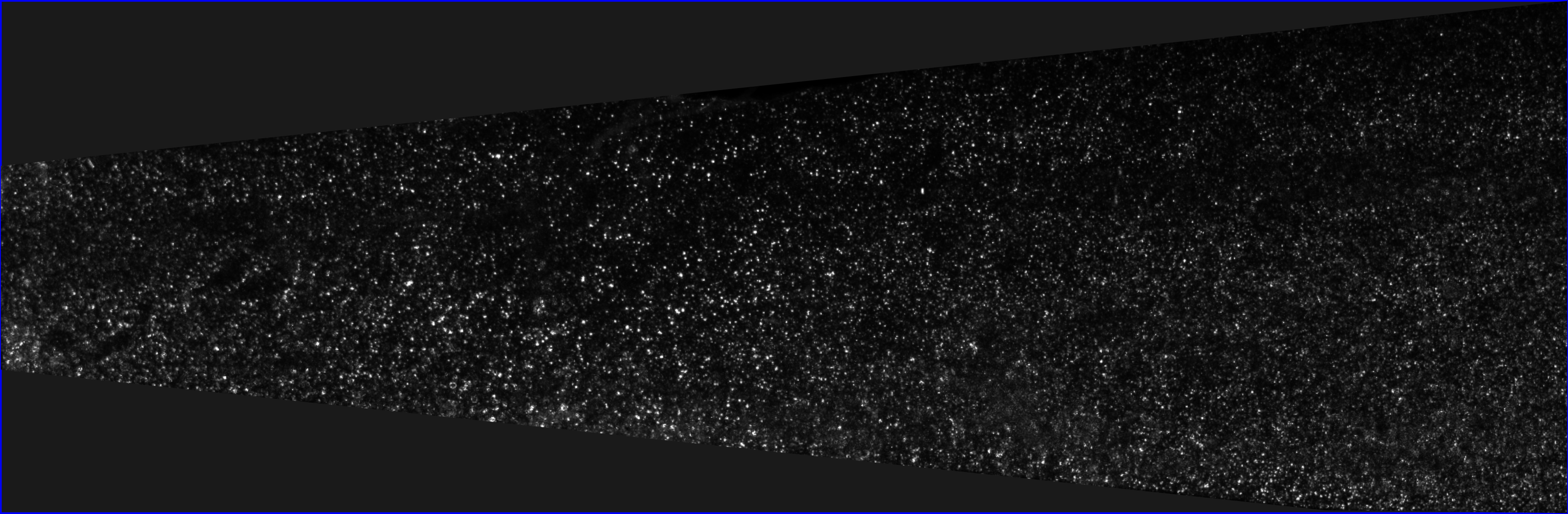}
\caption{\label{fig:raw PIV image}Raw PIV image.}
\end{figure}

The laser inter-pulse time is set to $10.5\,{\upmu}$s. A standard, decreasing window size, multipass processing scheme is used to calculate the velocity vector field. The three passes use $128\,\times\,128$, $64\,\times\,64$, and $32\,\times\,32$ pixel interrogation window sizes. Spatial resolution is improved through use of an overlap of $50$\% for all passes.
The resulting discretisation of the flow field is a grid with a spacing of $0.12$ nozzle widths between stations.
A vector-validation filter is used that removes anomalous vectors that exceed a predetermined range and interpolates the surrounding vector field to replace them. The Stokes number based on the maximum particle size, the nozzle width, and the average nozzle velocity is below $0.01$.
Errors associated with tracing accuracy are therefore bounded to be less than $1$\%.
The acoustic forcing signal in the PIV experiments was produced by a function generator operating independently of the PIV trigger generator. Consequently, the absolute phase of the acoustic forcing at the time of acquisition is unknown. However, the relative drift between the clocks of the two generators was characterised prior to the experiments and compensated for by reducing the PIV trigger period by $660$\,ns. This correction allows the relative phase of the acoustic forcing between successive PIV snapshots to be determined for the purpose of phase averaging. Throughout the experiments, the laser and camera were triggered at a nominal frequency of $10$\,Hz, subject to this timing correction. A raw image of the unexcited jet is shown in Fig.\,\ref{fig:raw PIV image}.
\subsection{Flow rates and excitation frequencies}
In the PIV experiments, the mass flow rate was limited to $1.7$\,g/s for all cases to limit the deposition of DEHS droplets on the top plate of the device, which otherwise obscure the view of the flow from the camera. The frequencies used to excite the flow with the loudspeaker were between $301$\,Hz and $801$\,Hz, which were found to be effective at inducing a jet response at this flow rate.
\\
In the time-resolved pressure experiments, the flow rate was kept above $3$\,g/s so that the response to the excitation recorded by the pressure transducer was large enough to maintain acceptable measurement uncertainty. The excitation frequency used in the time-resolved pressure experiments was $2.5$\,kHz, chosen because it is effective at the flow rates used in these experiments and because it is large enough to be modulated with a relatively high frequency, $f_\mathrm{m}$, without violating the Nyquist--Shannon sampling theorem analogy demonstrated by \citetnum{nicholls2022acoustically}{Nicholls \textit{et al.}} (which requires $f_\mathrm{m}<f_\mathrm{c}/2$). The range of flow rates used was $3.8$--$6.8$\,g/s.
\\
The consequence of these experimental constraints is that the PIV and time-resolved pressure measurements were necessarily obtained at different mass flow rates and carrier frequencies. However, the apparently large difference in dimensional carrier frequency does not correspond to a similarly large separation in the non-dimensional forcing conditions.
The Strouhal number is defined using the nozzle width and bulk nozzle velocity, $St_b = fb/U$, where $U = \dot{m}/(\rho bd)$.
The density used in the calculation of the Strouhal numbers for the PIV experiments is $\rho=1.27$\,kg/m$^3$, as obtained from the velocity profile fitting procedure described in \S\ref{sec:Unexcited jet: velocity profile and centreline geometry}. An elevated back-pressure is expected in these experiments as a result of the more restricted outlet.
A nominal air density of $\rho = 1.2$\,kg/m$^3$ is used for the pressure measurement experiments, for which the channel discharges directly to atmospheric conditions.
The PIV experiments span $St_{b}=0.08$--$0.22$, while the pressure experiments span $St_{b}=0.17$--$0.30$, such that the two ranges overlap. More importantly, the two experiments serve distinct validation purposes. The PIV measurements are used to assess the modelling assumptions concerning the time-averaged velocity field and the effect of acoustic excitation on jet spreading, whereas the time-resolved pressure measurements are used to assess the predicted bulk jet dynamics. In the latter experiments, $f_\mathrm{c}$ is the carrier frequency used to produce the acoustically induced change in jet spreading; the frequency at which the dynamic response is interrogated is the modulation frequency, $f_\mathrm{m}$, which is varied independently. Consequently, matching the dimensional carrier frequency between the two experiments is neither required nor intended for the dynamic model comparison.
%
%
\section{PIV results}
\label{sec:PIV results}
The PIV experiments are used to assess three elements required for the subsequent model validation: the assumed form and geometry of the mean jet, the relationship between acoustic excitation, jet spreading and jet position, and the use of the downstream total pressure measurement as a proxy for jet position.
\subsection{Unexcited jet: velocity profile and centreline geometry}
\label{sec:Unexcited jet: velocity profile and centreline geometry}
\begin{figure*}
\centering
\includegraphics[width=0.8\textwidth]{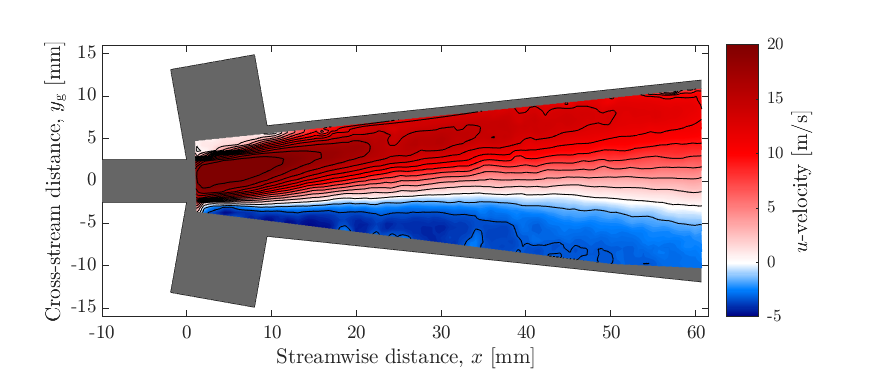}
\caption{\label{fig:unexcited mean velocity magnitude}Unexcited, time-average, streamwise velocity ($N=200$ PIV frames) with $\dot{m} = 1.7 \pm 0.057$\,g/s.}
\end{figure*}

The time-averaged ($N=200$ PIV frames) streamwise velocity field of the unexcited jet is shown in Fig.\,\ref{fig:unexcited mean velocity magnitude}.
%
%
%
%
The model assumes that the jet takes the G\"{o}rtler velocity profile, with the spread parameter in the original formulation \cite{nicholls2023analytical} taken as the free jet value, $\sigma = 7.7$.
To assess separately the assumed profile shape and the value of its spread parameter, the position of the jet centreline was estimated from the flow field in Fig.\,\ref{fig:unexcited mean velocity magnitude}. The G\"{o}rtler profile was initially fitted to the velocity profile at each streamwise station between the nozzle orifice and approximately $6$ nozzle widths downstream.
The decision variables were the cross-stream position of the profile centre at each station and the spread parameter, $\sigma$, which was constant across all stations.
The optimisation was performed at two levels. For a given value of the spread parameter, the cross-stream position of the G\"{o}rtler profile centre at each streamwise station was determined by minimising the root-mean-square difference between the fitted and measured velocities. The sum of these residuals across all streamwise stations was then used as the objective function in the global optimisation of the spread parameter.
The static pressure was not measured so the density is unknown. The spanwise velocity profile is also uncertain, but the G\"{o}rtler profile is two-dimensional. As shown by Eq.~(\ref{eq:Gortler streamwise velocity profile}), these uncertainties, combined with the uncertainty in the mass flow rate, affect the global scaling of the velocity profile at every streamwise station, which introduces error to the fitted spread parameter.
As such, the density was included alongside the spread parameter as a decision variable in the global optimisation for the unexcited flow case, yielding a value of $\rho = 1.27$\,kg/m$^3$.
This density was then used for the cases where acoustic excitation was applied, as described in {\S}\ref{sec:Effect of acoustic excitation}. To quantify the uncertainty in $\sigma$ as a result of the uncertainty in the mass flow rate, the bounding values were propagated through the optimisation (using the fixed density for the nominal case) in order to give an indication of the sensitivity to this parameter. The cross-stream position of the profile centre was unaffected by the uncertainty in the mass flow rate.
The width of each profile used for the optimisation was defined by the velocity in the local jet direction surpassing a threshold of $65$\% of the maximum velocity in each profile. Stations downstream of $x=3.7\,b$ showed a sharp levelling off of the profile on the attached side because of the influence of the wall. This caused a deterioration in the quality of the fit, which tended to produce overly spread G\"{o}rtler profiles. To avoid this behaviour, the streamwise stations for fitting were limited to between the nozzle orifice and $x=3.7\,b$.

\begin{figure*}
\centering
	\begin{subfigure}{0.5\textwidth}
	\centering
	\includegraphics[width=\textwidth]{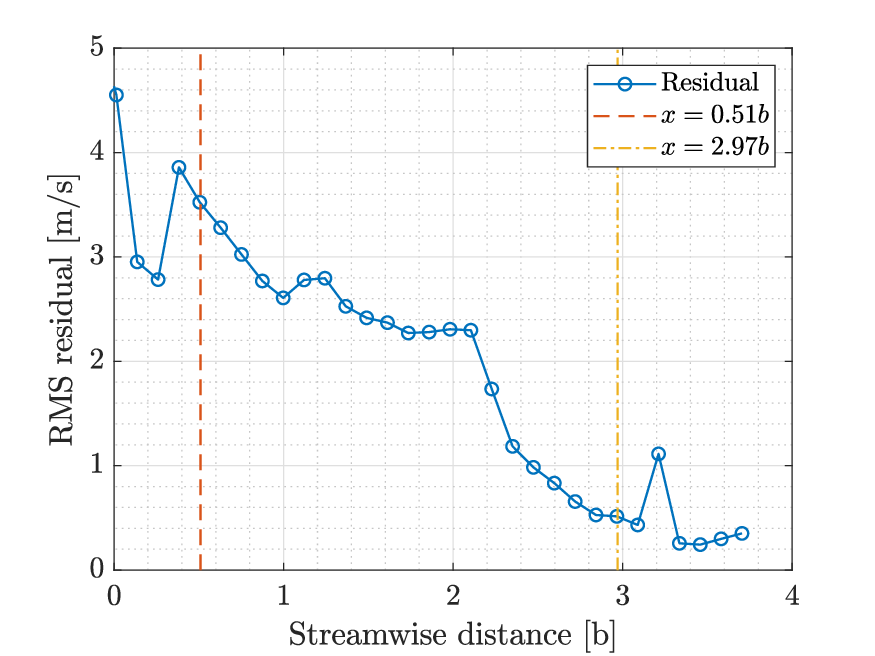}
	\caption{\label{fig:residuals from gortler fit}Root-mean-square velocity residual at each streamwise station for the fitted G\"{o}rtler profile.}
	\end{subfigure}
	\linebreak
	\begin{subfigure}{0.48\textwidth}
	\centering
	\includegraphics[width=\textwidth]{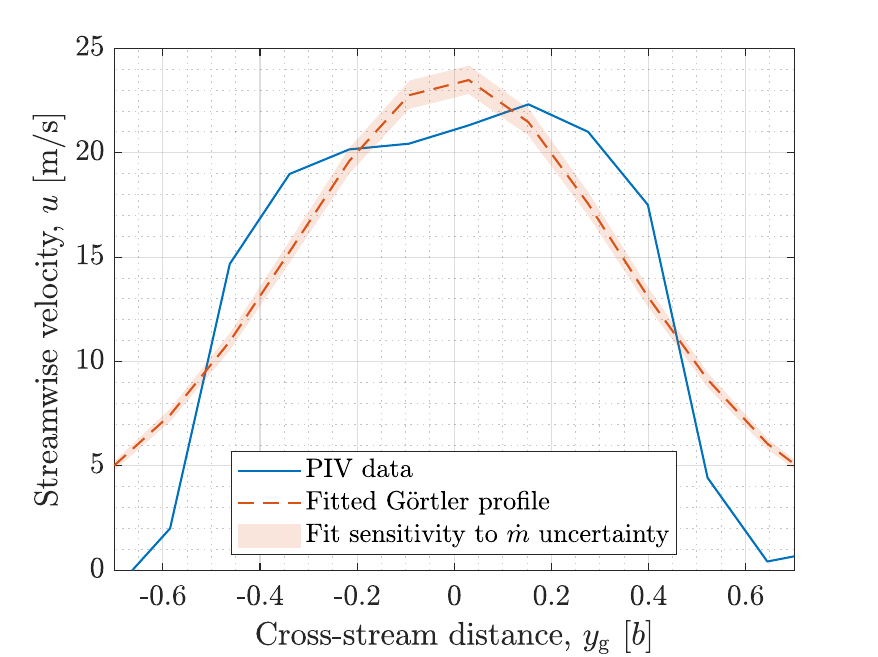}
	\caption{\label{fig:velocity profile at x = 0.5b and gortler fit}Velocity profile and G\"{o}rtler fit at $x = 0.51b$. Cross-stream distance is relative to G\"{o}rtler centre.}
	\end{subfigure}
	\hspace{1em}
	\begin{subfigure}{0.48\textwidth}
	\centering
	\includegraphics[width=\textwidth]{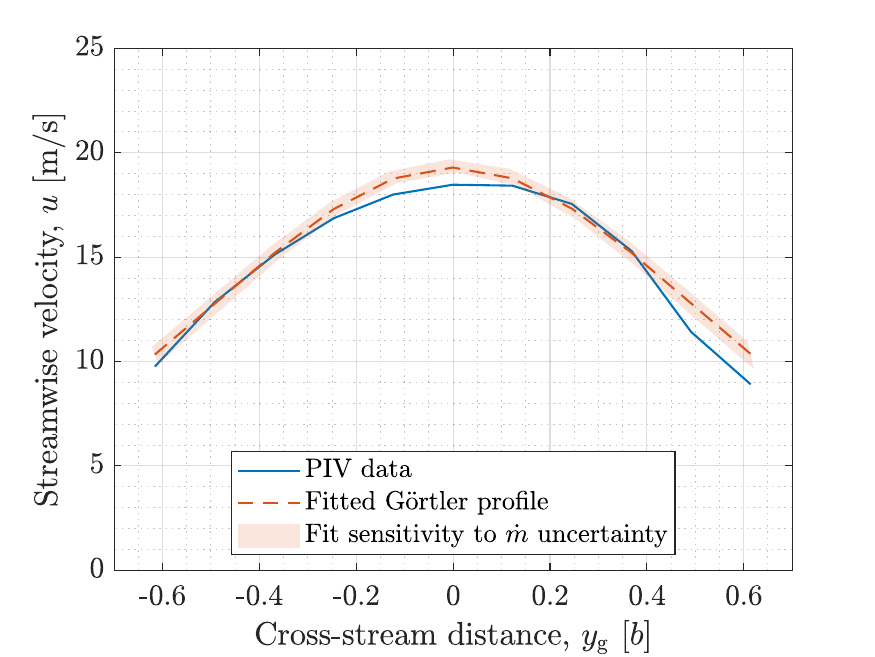}
	\caption{\label{fig:velocity profile at x = 3.2b and gortler fit}Velocity profile and G\"{o}rtler fit at $x = 2.97b$. Cross-stream distance is relative to G\"{o}rtler centre.}
	\end{subfigure}
	\caption{\label{fig:Gortler profile fit and residuals}G\"{o}rtler profile fit to PIV data and residuals, nominal spread parameter ${\sigma}=10.6$.}
\end{figure*}

The optimisation produced a nominal spread parameter of $\sigma = 10.6$ with bounds $10.0 < \sigma < 11.8$. The residual contributions at each streamwise location are shown in Fig.\,\ref{fig:Gortler profile fit and residuals}, along with exemplary streamwise velocity profiles at downstream stations $x = 0.51b$ and $x = 2.97b$. The uncertainty due to the mass flow rate and its subsequent propagation to the spread parameter is indicated by the shaded regions.
%
%
The local minimum in the residual at $x \approx 0.2b$ is attributed to optical imperfections caused by DEHS droplets adhering to the top plate in the region immediately downstream of the nozzle orifice ($0 \leq x \leq 0.4b$). Repeating the optimisation with the first three streamwise stations excluded yielded a spread parameter of $\sigma = 10.4$, compared with $\sigma = 10.6$ when all stations were included. The inclusion of these stations therefore has little bearing on the fitted spread parameter, and they have been retained in the optimisation.
The error in the fit decreases as the jet velocity profile develops from the relatively square profile at $x=0.51b$ in Fig.\,\ref{fig:velocity profile at x = 0.5b and gortler fit}, indicating that the jet profile approaches that of a free jet. The quality of the fit in Fig.\,\ref{fig:velocity profile at x = 3.2b and gortler fit} suggests that the G\"{o}rtler profile captures the experimentally-determined profile well for a large portion of the distance between the nozzle orifice and the jet attachment point. The results therefore support the use of the G\"{o}rtler profile away from the immediate nozzle region, although the fitted spread parameter, \(\sigma=10.6\), differs from the free-jet value \(\sigma=7.7\) used in the original model.
The significance of this difference for the model parameters is considered in {\S}\ref{sec:Discussion of sigma Chapter 4}.

\begin{figure}
\centering
	\begin{subfigure}{0.48\textwidth}
	\centering
	\includegraphics[width=\textwidth]{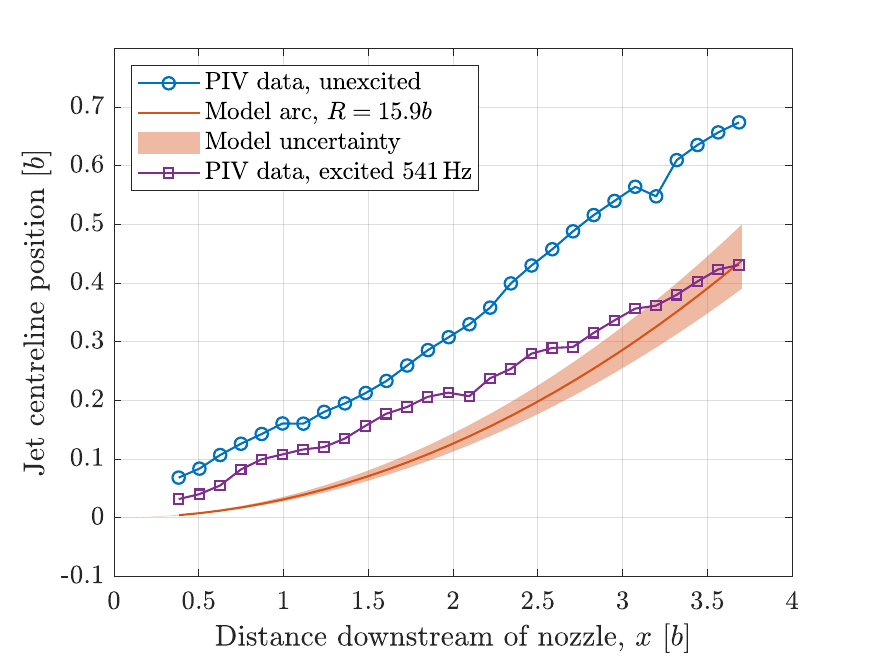}
	\caption{\label{fig:jet centreline position from PIV data cf R=15.4b arc}Position}
	\end{subfigure}
	\hspace{2mm}
	\begin{subfigure}{0.48\textwidth}
	\centering
	\includegraphics[width=\textwidth]{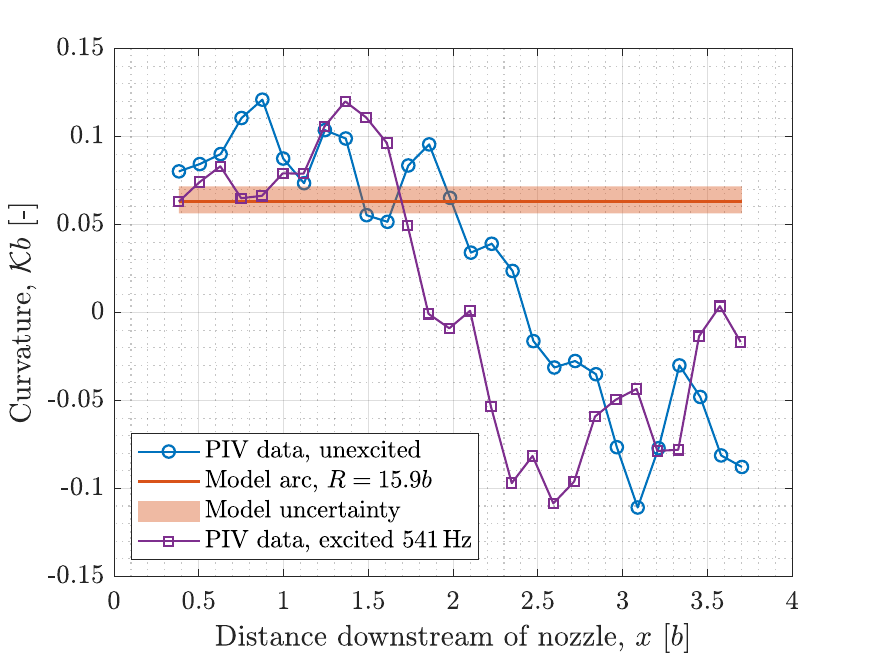}
	\caption{\label{fig:jet curvature PIV and model}Curvature}
	\end{subfigure}
	\caption{\label{fig:jet centreline arc assessment}Comparison of jet centreline between PIV measurements (unexcited, blue and excited at $541$\,Hz, purple) and circular arc in model (red).}
\end{figure}

The model assumes that the jet centreline follows a circular arc. In \cite{nicholls2023analytical} the radius of curvature was estimated to be $R = 15.9b$ for the value of the wall setback in this paper, $D = 1.3\,b$, based on data in the literature \cite{bourque1960reattachment, sawyer1960flow}.
The position of the jet centreline, $z_\text{c}(x)$ (the transverse distance of the jet centreline from the nozzle axis), was obtained from the centres of the fitted G\"{o}rtler profiles at each downstream station and is plotted in Fig.\,\ref{fig:jet centreline position from PIV data cf R=15.4b arc} alongside the circular arc of radius $R=15.9b$ used in the model and its associated uncertainty. The local curvature of the experimentally determined jet centreline was calculated by numerical differentiation of the fitted centreline coordinates, according to
\begin{equation}
\mathcal{K} = \frac{\frac{{d}^2 z_\text{c}}{{d}x^2}}{\left(1+\frac{{d}z_\text{c}}{{d}x}^2\right)^{3/2}}.
\label{eq:jet centreline curvature}
\end{equation}
The resulting dimensionless curvature, $\mathcal{K}b$, is plotted in Fig.\,\ref{fig:jet curvature PIV and model} alongside the constant dimensionless curvature, $b/R$, assumed in the model.
%
%
%
The PIV data show that, at the most upstream stations, the jet centreline is inclined towards the wall more than the circular arc, resulting in poor agreement in the centreline position for the subsequent downstream stations.

A more stringent assessment of the circular-arc assumption is provided by the local curvature in Fig.~\ref{fig:jet curvature PIV and model}. Close to the nozzle, the measured curvature is positive and of a similar magnitude to the constant curvature assumed by the model. Further downstream, however, the measured curvature decreases and changes sign at approximately $x=2.5b$, after which the experimental curvature increasingly departs from the constant-curvature representation. The experimental jet therefore exhibits substantial spatial variation in curvature that cannot be represented by a single circular arc.

The circular-arc assumption is coupled to the representation of the regions on either side of the jet as lumped volumes, each having a single pressure ($p_\mathrm{B1}$ and $p_\mathrm{B2}$). This necessarily neglects spatial variations in the pressure field and hence in the local jet curvature.
Such variations can be expected to become increasingly important downstream as the jet approaches and interacts with the attachment wall, which locally modifies the flow and pressure field. The departure from constant curvature observed in Fig.~\ref{fig:jet curvature PIV and model} is therefore consistent with a limitation inherent in the lumped-pressure representation.
This is an important approximation because the radius of curvature defines the model operating point and consequently influences the predicted dynamic response. Nevertheless, the purpose of the reduced-order model is not to reproduce the spatially resolved jet shape, but to describe its bulk dynamics using a single time-varying curvature. The significance of the approximation must therefore ultimately be assessed through the resulting dynamic predictions. As shown in {\S}\ref{sec:Pitot probe results}, despite the spatial variation in curvature observed here, the model reproduces the principal characteristics of the experimentally determined frequency responses and their variation with flow rate.
\subsection{Effect of acoustic excitation}
\label{sec:Effect of acoustic excitation}
\begin{figure*}
\centering
	\begin{subfigure}{0.8\textwidth}
	\centering
	\includegraphics[width=\textwidth]{unexcited_mean_u_velocity_field_contour_lines.eps}
	\caption{\label{fig:unexcited flow field repeat}Unexcited}
	\end{subfigure}
	\begin{subfigure}{0.8\textwidth}
	\centering
	\includegraphics[width=\textwidth]{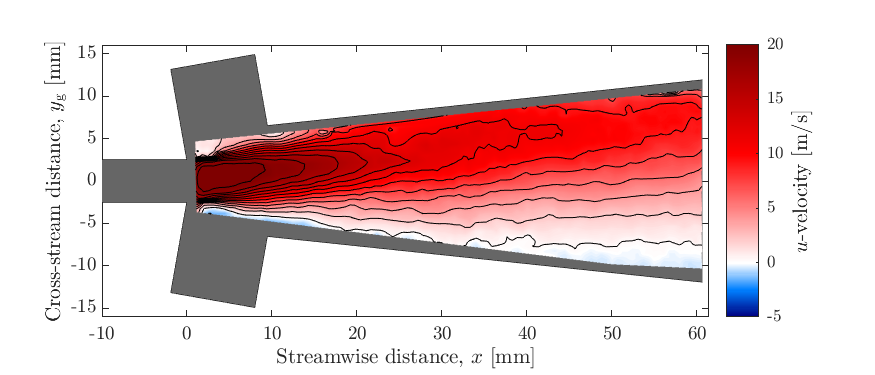}
	\caption{\label{fig:US excited mean velocity magnitude 30mVpp 501 Hz}Excited at $541$\,Hz.}
	\end{subfigure}
	\caption{\label{fig:Unexctied and US excited flow fields side-by-side}Time-averaged streamwise velocity: (a) unexcited ($N=200$, copy of Fig.\,\ref{fig:unexcited mean velocity magnitude}); and (b) excited from the unattached side at $541$\,Hz ($N=100$). The black contour lines correspond to the same velocities in both subfigures.}
\end{figure*}

Experiments were conducted where the flow was excited from the unattached side at a range of frequencies and a $4.2$\,V\textsubscript{RMS} input amplitude to the audio amplifier, corresponding to an acoustic power of approximately $2.3$\,W. The excitation frequencies used were found to be effective at influencing the jet spreading and position at the flow rate used.
The time-averaged flow field in the $541$\,Hz case, one of the most effective excitation frequencies, is shown in Fig.\,\ref{fig:US excited mean velocity magnitude 30mVpp 501 Hz} next to the unexcited flow field in Fig.\,\ref{fig:unexcited flow field repeat} (copied from Fig.\,\ref{fig:unexcited mean velocity magnitude} for convenience). Note that frequencies were chosen to be non-integer multiples of the frame rate ($10$\,Hz) to avoid aliasing the response to DC, which, after averaging, would result in a phase-averaged rather than a time-mean flow field. It should be noted that the phase angles are relative to an arbitrary phase origin because of the experimental setup.
Under excitation, the jet spreads more rapidly, the potential core is shortened, and the jet approaches the attachment wall at a more acute angle. The reduced curvature of the jet is consistent with a reduction in the magnitude of the transverse pressure difference across it.
In the unexcited flow field, the dividing streamline on the unattached side is clearly visible as a white streak that gradually bends downwards towards the lower wall. In the excited flow field, the dividing streamline on the unattached side bends down to strike the lower wall much further upstream.
These observations match the expectations described in \cite{nicholls2023analytical}.
The Strouhal number associated with $541$\,Hz is $St_{b} = 0.15$.

\begin{figure*}
\centering
	\begin{subfigure}{0.49\textwidth}
	\centering
	\includegraphics[width=\textwidth]{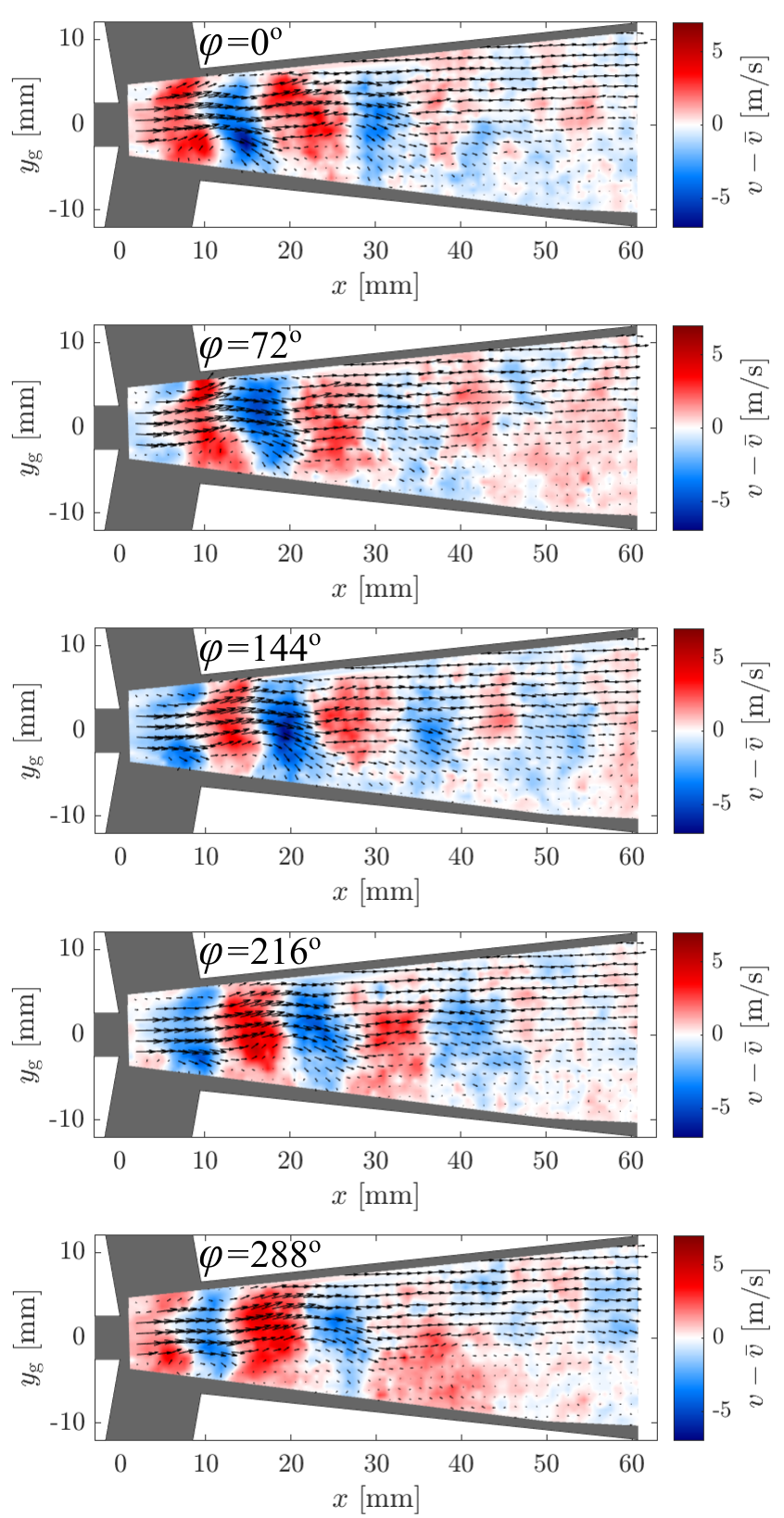}
	\caption{\label{fig:541Hz v-velocity}Mean-subtracted transverse velocity, $v-\bar{v}$}
	\end{subfigure}
	\begin{subfigure}{0.49\textwidth}
	\centering
	\includegraphics[width=\textwidth]{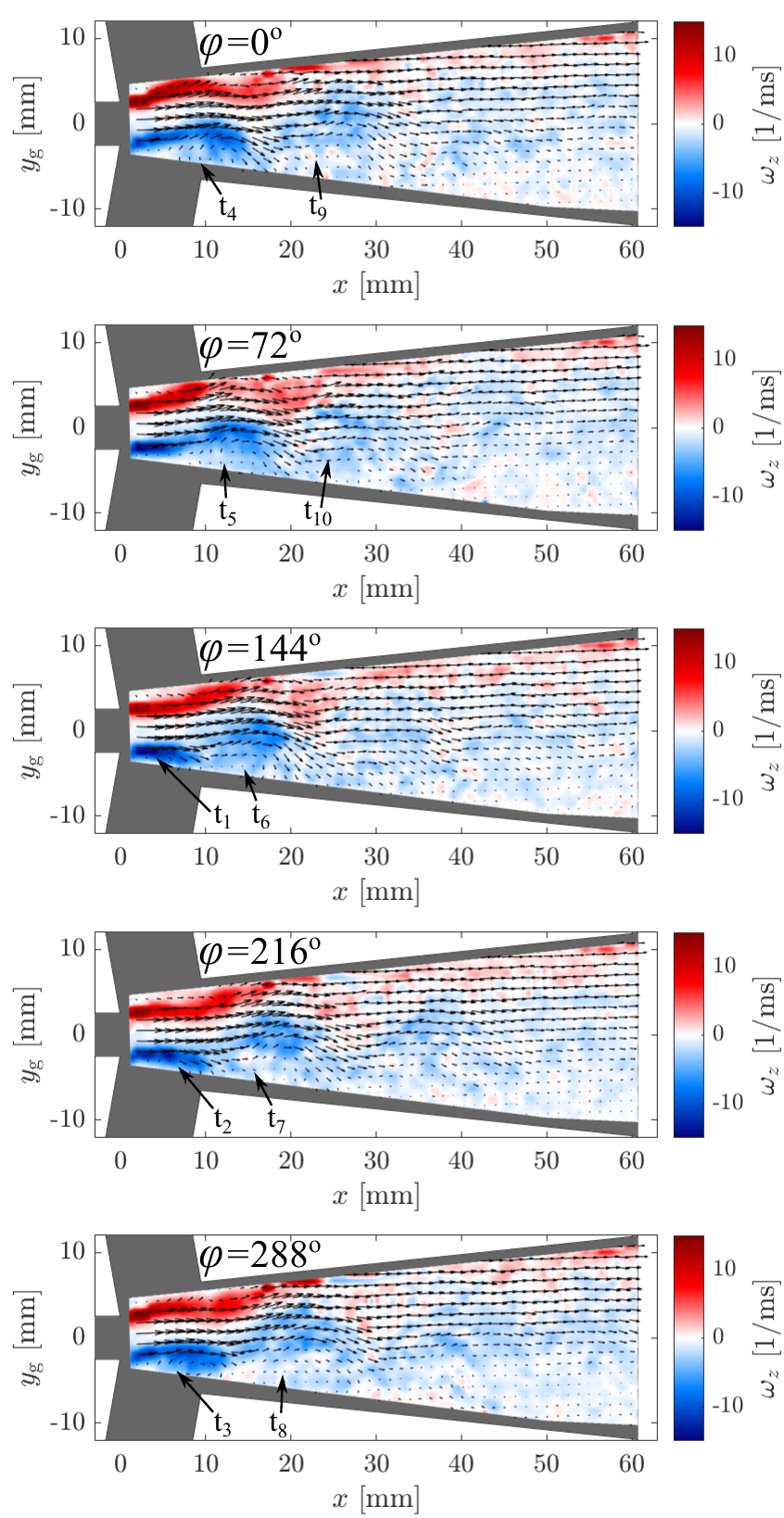}
	\caption{\label{fig:541Hz vorticity}Spanwise vorticity, $\omega$}
	\end{subfigure}
	\caption{\label{fig:phase average flow fields 541 Hz}Phase-averaged flow fields, excited from the unattached side at $541$\,Hz. The labels $t_i$ indicate successive stages in the development and downstream convection of the vortical structures on the unattached side, in chronological order.}
\end{figure*}

\begin{figure*}
\centering
	\begin{subfigure}{0.49\textwidth}
	\centering
	\includegraphics[width=\textwidth]{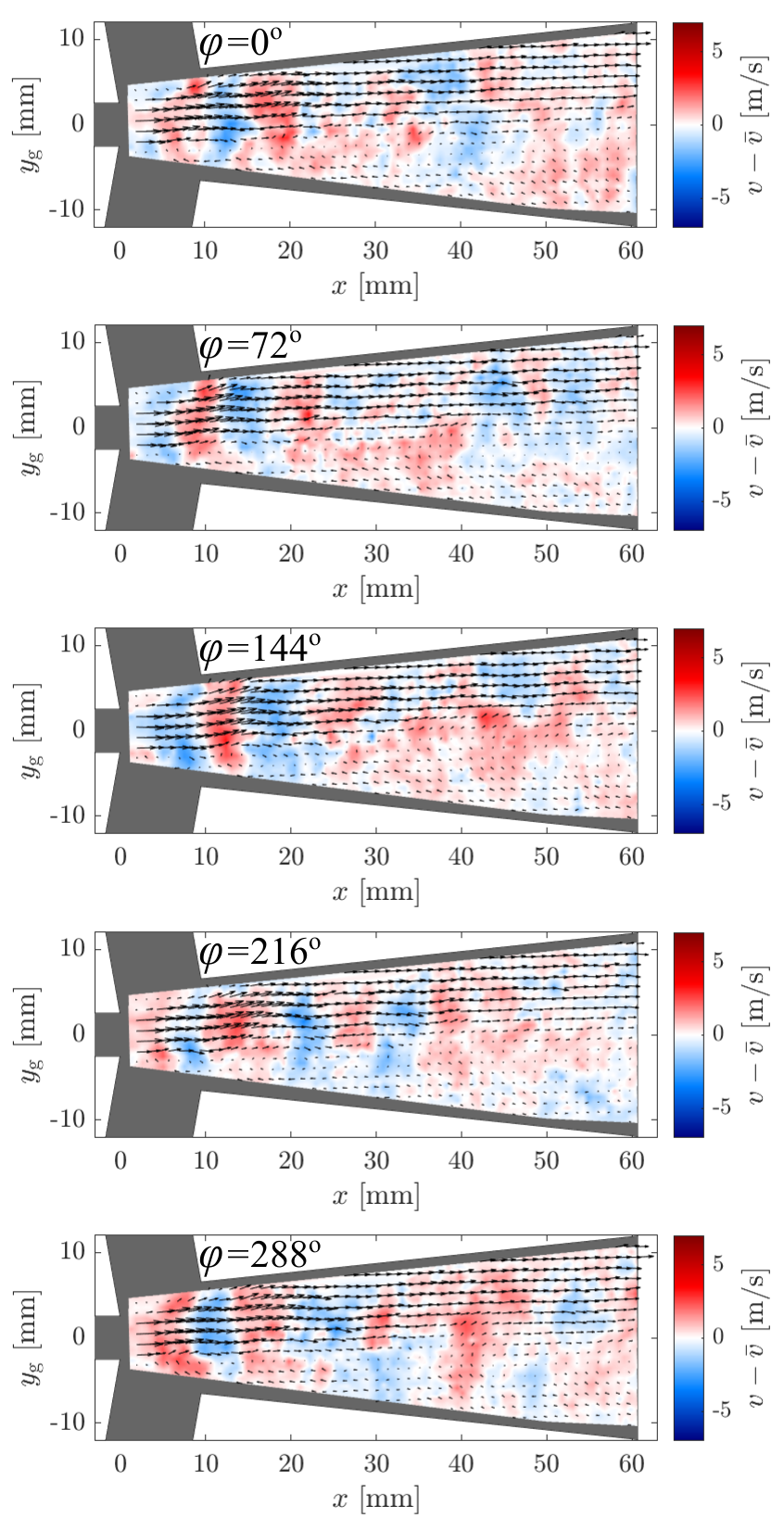}
	\caption{\label{fig:801Hz v-velocity}Mean-subtracted transverse velocity, $v-\bar{v}$}
	\end{subfigure}
	\begin{subfigure}{0.49\textwidth}
	\centering
	\includegraphics[width=\textwidth]{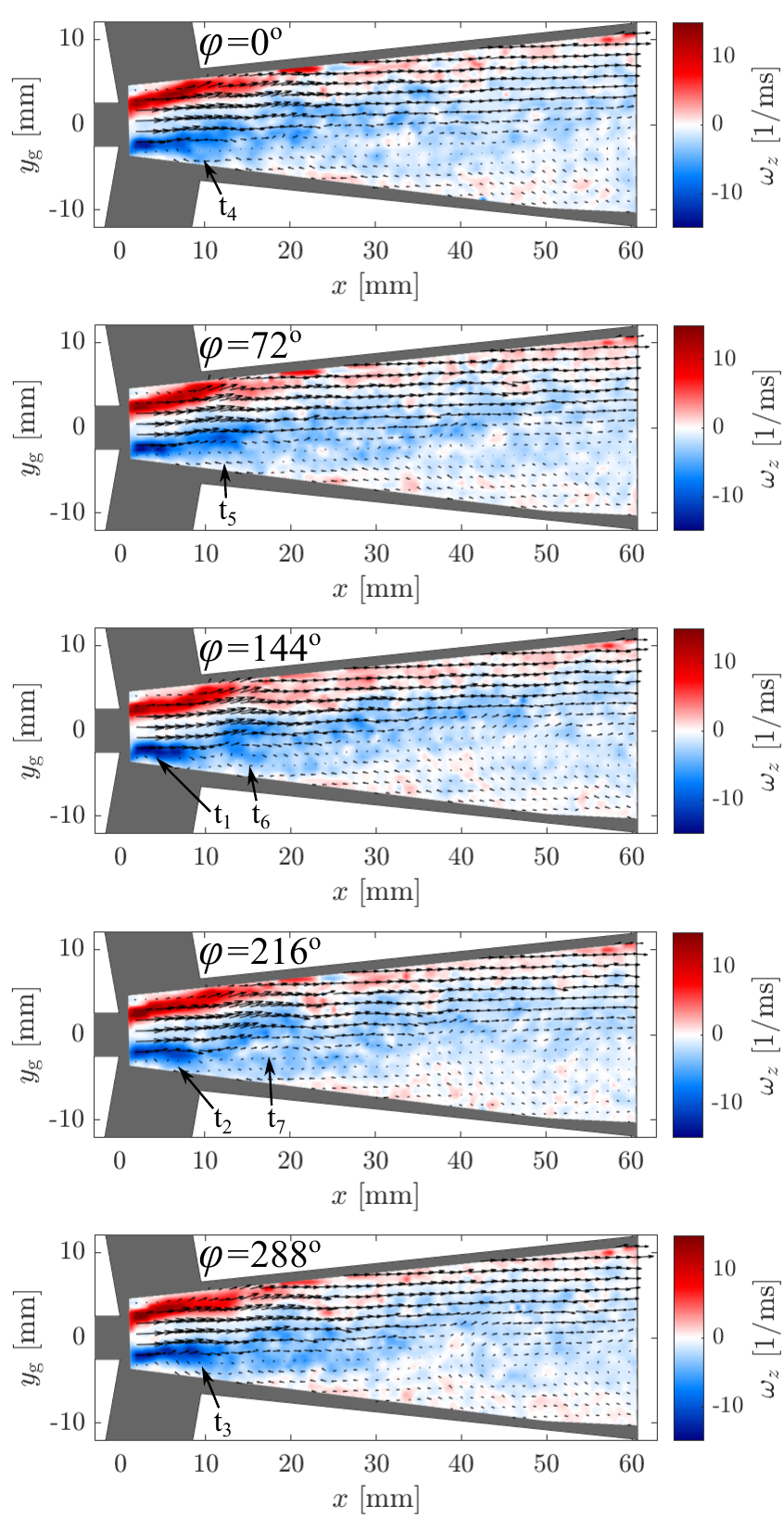}
	\caption{\label{fig:801Hz vorticity}Spanwise vorticity, $\omega$}
	\end{subfigure}
	\caption{\label{fig:phase average flow fields 801 Hz}Phase-averaged flow fields, excited from the unattached side at $801$\,Hz. The labels $t_i$ indicate successive stages in the development and downstream convection of the vortical structures on the unattached side, in chronological order.}
\end{figure*}

Phase-averaging was performed on the snapshots to investigate the jet response at the forcing frequency. The forcing frequency was aliased to $1$\,Hz by the $10$\,Hz sampling frequency, so that the $100$ snapshots were sorted into $10$ bins with a width of $36^\text{o}$, with $10$ snapshots in each bin for averaging. Figures~\ref{fig:541Hz v-velocity} and \ref{fig:541Hz vorticity} show the mean-subtracted transverse velocity and the spanwise vorticity, respectively, at every other phase bin.
The data show that the jet responds with a transverse, antisymmetric flapping motion, similar to the response described in a previous publication \cite{nicholls2023reattaching}, which showed data at $501$\,Hz and at a higher forcing amplitude, $50\,\mathrm{mV}_\mathrm{pp}$. On the unattached side, a vortex rolls up and propagates downstream; its downstream progression is tracked by labels $t_i$. As a comparison, the response to forcing at $801$\,Hz, which is later demonstrated to have very little effect on the time-averaged jet, is shown in Fig.~\ref{fig:phase average flow fields 801 Hz} with the same colour scale.
In the $801$\,Hz case, the response has a qualitatively similar structure with a shorter spatial wavelength as expected, but a reduced magnitude. The unattached side vortex that rolls up is less coherent and the mean vortex sheet is not broken up to the same degree as at $541$\,Hz. These phase-locked responses are representative of all the frequencies tested in the PIV experiments.

The flow field snapshots support the notion that the effect of the acoustic excitation is to enhance the turbulent mixing in the shear layer, and more specifically that the enhancement is biased to the unattached side. The unattached side vortex roll-up is stronger than on the attached side. This suggests that the expected corresponding increase in the entrainment rate is also biased to the unattached side, although volumetric PIV data would be required to confirm this. Mair \& Bacic \cite{mair2019dynamics} used LES data of a similar geometry to show that unattached side forcing achieves a biased entrainment enhancement at laminar flow conditions when excited at the shear layer mode, $St_\theta = 0.012$. Results from exciting at $501$\,Hz with a forcing amplitude of $50\,\mathrm{mV}_\mathrm{pp}$ for the present geometry were reported in \cite{nicholls2023reattaching}, with the excitation directed from the unattached side and from the attached side in separate experiments. A comparison of the phase-averaged flow fields demonstrated that the flow was indifferent to the forcing side, suggesting that, in the present geometry, the difference in the vortex roll-up on the attached and unattached sides is a consequence of the asymmetry of the mean flow field. There is space for a larger vortex to roll up and convect on the unattached side, as well as a greater streamwise distance along which it enhances mixing. On the attached side, the narrow separation bubble and the proximity of the wall limit the strength of vortex that can develop there, and the jet reattachment point limits the streamwise length over which it exists. 

While the phase-averaged flow fields provide insight into the physical mechanisms through which the acoustic excitation influences the jet, it is the resulting changes in the time-averaged flow field that the model seeks to capture. A G\"{o}rtler velocity profile was therefore fitted to the time-averaged flow fields for each excitation frequency in the same manner as for the unexcited data, using the same value of density obtained from the unexcited fit described in {\S}\ref{sec:Unexcited jet: velocity profile and centreline geometry}.
Figure \ref{fig:jet centreline arc assessment} shows the jet centreline position and curvature at the fitted G\"{o}rtler profile centres for the mean flow in the $541$\,Hz case. This reveals that the jet is further from the attachment wall than in the unexcited case at all the streamwise stations in the range investigated. The curvature plot shows that the jet begins to bend away from the wall further upstream than in the unexcited case: the point of inflection has moved upstream by approximately $0.6$ nozzle widths. These results confirm quantitatively that the jet attachment is weakened by excitation at $541$\,Hz.

\begin{figure}
\centering
\includegraphics[width=0.6\textwidth]{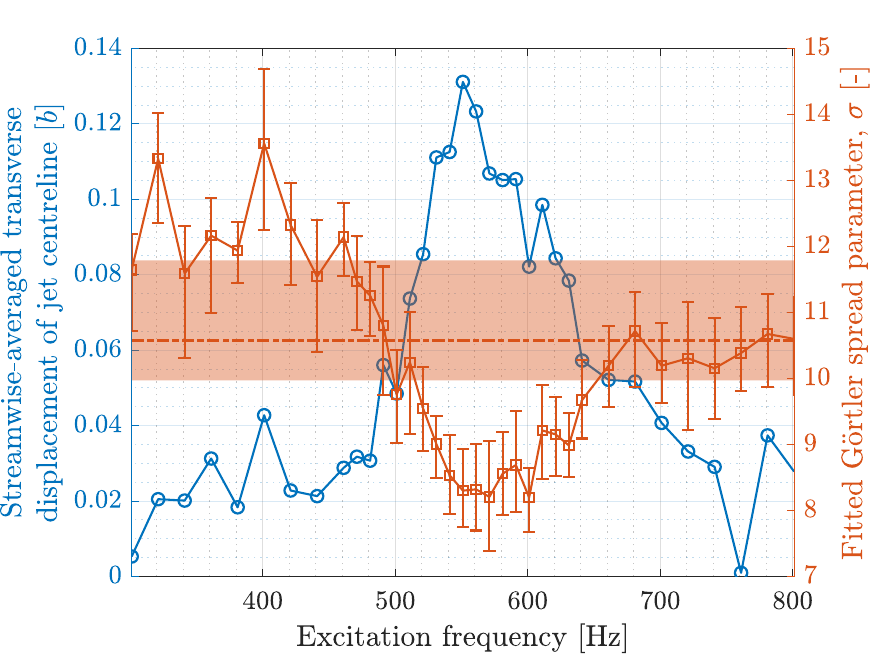}
\caption{\label{fig:delta yc and fitted sigma effect of excitation}Effect of excitation vs frequency: spatially averaged transverse displacement of the fitted jet centreline relative to the unexcited case (blue, circles) and fitted spread parameter (red, squares). Unexcited spread parameter shown as red dash-dot horizontal line, and its uncertainty is the region shaded red.}
\end{figure}

To compare across the other frequencies tested, the fitted G\"{o}rtler profile centres for each case were averaged over the streamwise stations to produce a representative jet position for each excitation frequency. The corresponding average unexcited G\"{o}rtler profile centre was then subtracted from that for each excitation frequency to give a representative transverse translation in the jet position.
These values are plotted against excitation frequency on the left-hand axis of Fig.\,\ref{fig:delta yc and fitted sigma effect of excitation}, with the corresponding fitted G\"{o}rtler profile spread parameters on the right-hand axis. The error bars in the fitted spread parameters result from the propagation of the uncertainty in the mass flow rate. The unexcited spread parameter and its uncertainty are also included.
Figure \ref{fig:delta yc and fitted sigma effect of excitation} shows that excitation reduces the fitted spread parameter for the frequencies surrounding $550$\,Hz, corresponding to increased spreading.
The fitted spread parameter and mean jet position are negatively correlated, with $r = -0.74$. Thus, frequencies producing greater apparent spreading also produce greater displacement of the jet away from the attachment wall, consistent with the coupling assumed by the model.

One possible contributor to the peak in jet response around $550$\,Hz in Fig.~\ref{fig:delta yc and fitted sigma effect of excitation} is an acoustic resonance associated with a standing wave between the loudspeaker and the terminating plate at the downstream end of the channel. The length of this path is approximately $319$\,mm, which, assuming pressure antinodes at the loudspeaker and the terminating plate, gives a fundamental standing-wave frequency of $f=c/(2L)\approx530$~Hz. The frequency dependence of the response in Fig.~\ref{fig:delta yc and fitted sigma effect of excitation} may therefore reflect the acoustic response of the experimental apparatus rather than the receptivity of the flow to excitation.

The flapping motion of the jet is responsible for the increased time-averaged spreading, whereas the G\"{o}rtler profile assumes a steady jet and that isotropic turbulence is responsible for the spreading.
Consequently, the spread parameter obtained by fitting a steady G\"{o}rtler profile to the time-averaged field should be interpreted as a parameter describing the mean velocity distribution, rather than necessarily as a direct measure of entrainment. The present planar measurements do not permit the three-dimensional entrained mass flow to be determined. Nonetheless, the coherent structures associated with the flapping motion are expected to enhance the entrainment rate. 
The implications of the flapping motion for the model are discussed further in {\S}\ref{sec:Phase-averaged jet response}.
\subsection{Validation of downstream pressure measurement}
\label{sec:Validation of downstream pressure measurement}
\begin{figure}
\centering
\includegraphics[width=0.6\textwidth]{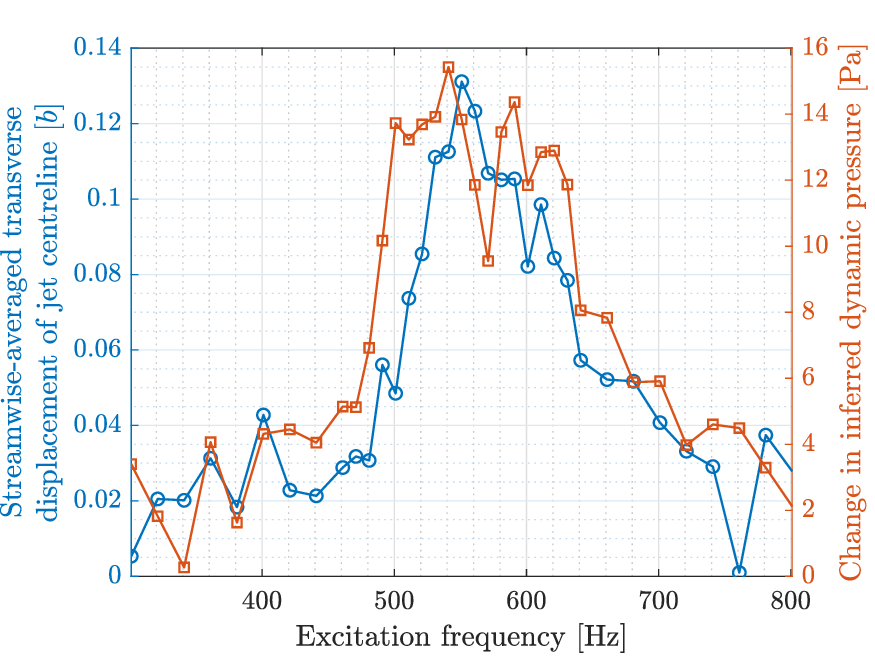}
\caption{\label{fig:delta yc and delta pdyn effect of excitation}Effect of excitation vs frequency: spatially averaged transverse displacement of the fitted jet centreline relative to the unexcited case (blue, circles) and change in dynamic pressure at measurement point (red, squares).}
\end{figure}

As explained in {\S}\ref{sec:experimental setup for model validation}, the measurement used for the time-resolved pressure measurements is the total pressure on the nozzle centreline, $17$ nozzle widths downstream of the nozzle orifice.
To assess whether the downstream total pressure measurement used in the dynamic experiments provides a suitable proxy for jet position, the test section was translated to bring the probe location (Fig.~\ref{fig:Diverging channel device}) into the PIV field of view.
A new unexcited, baseline experiment was conducted, followed by the experiments at the same series of excitation frequencies between $301$ and $801$\,Hz at the same voltage, $4.2$\,V\textsubscript{RMS}. The streamwise velocity at the measurement location was extracted, $u_{17b}$, and the dynamic pressure computed for each case, $0.5{\rho}u_{17b}^2$.
The change in dynamic pressure inferred from the PIV velocity at this location,
\begin{equation}
\label{eq:change in dynamic pressure at x = 17b}
{\Delta}p_\text{dyn} = \frac{1}{2}{\rho}u_{17b}^2(f) - \frac{1}{2}{\rho}u_{17b,\text{unexc}}^2,
\end{equation}
is compared with the mean jet displacement in Fig.~\ref{fig:delta yc and delta pdyn effect of excitation}.
The two quantities exhibit a strong positive correlation, $r = 0.88$, supporting the use of the downstream total pressure measurement as a steady-state proxy for jet position. The use of the total pressure measurement as a proxy for jet position therefore relies on the assumption that the changes in total pressure at this location are dominated by changes in the dynamic pressure.

The PIV measurements support the principal mean-flow relationships required by the model: the developed jet is reasonably represented by a G\"{o}rtler velocity profile; acoustic excitation produces coupled changes in the apparent jet spreading and position; and the downstream total pressure measurement provides a suitable steady-state proxy for jet position. The origin of the spreading enhancement has been shown to be an transverse flapping motion of the jet at the forcing frequency. The measurements also expose limitations of the reduced-order description, most notably the spatial variation of jet curvature.
%
%
%
%
%
%
\section{Time-resolved pressure measurements}
\label{sec:Pitot probe results}
%
The PIV measurements in {\S}~\ref{sec:PIV results} were used to assess the assumptions underlying the model using the time-averaged flow field. The principal purpose of the model, however, is to predict the dynamic response of the jet, expressed as frequency responses between perturbations in the spread parameter, $\sigma$, and the jet angle, $\theta$. Since the PIV sampling rate was insufficient to resolve these dynamics, time-resolved pressure measurements were used for the dynamic validation.

The jet position is characterised in the model by the angle $\theta$, which is related geometrically to the radius of curvature, $R=g(\theta)$. Since it is difficult to measure either $\theta$ or $R$ dynamically, the total pressure $p_{0,\mathrm{out}}$, measured by the probe on the channel centreline at $x=17b$, is used as an experimental proxy for jet position. The PIV measurements in Fig.~\ref{fig:delta yc and delta pdyn effect of excitation} showed a strong correlation between the mean jet position and the dynamic pressure at this location, supporting this choice for the time-resolved measurements.

\begin{figure}
\centering
\includegraphics[width=0.65\textwidth]{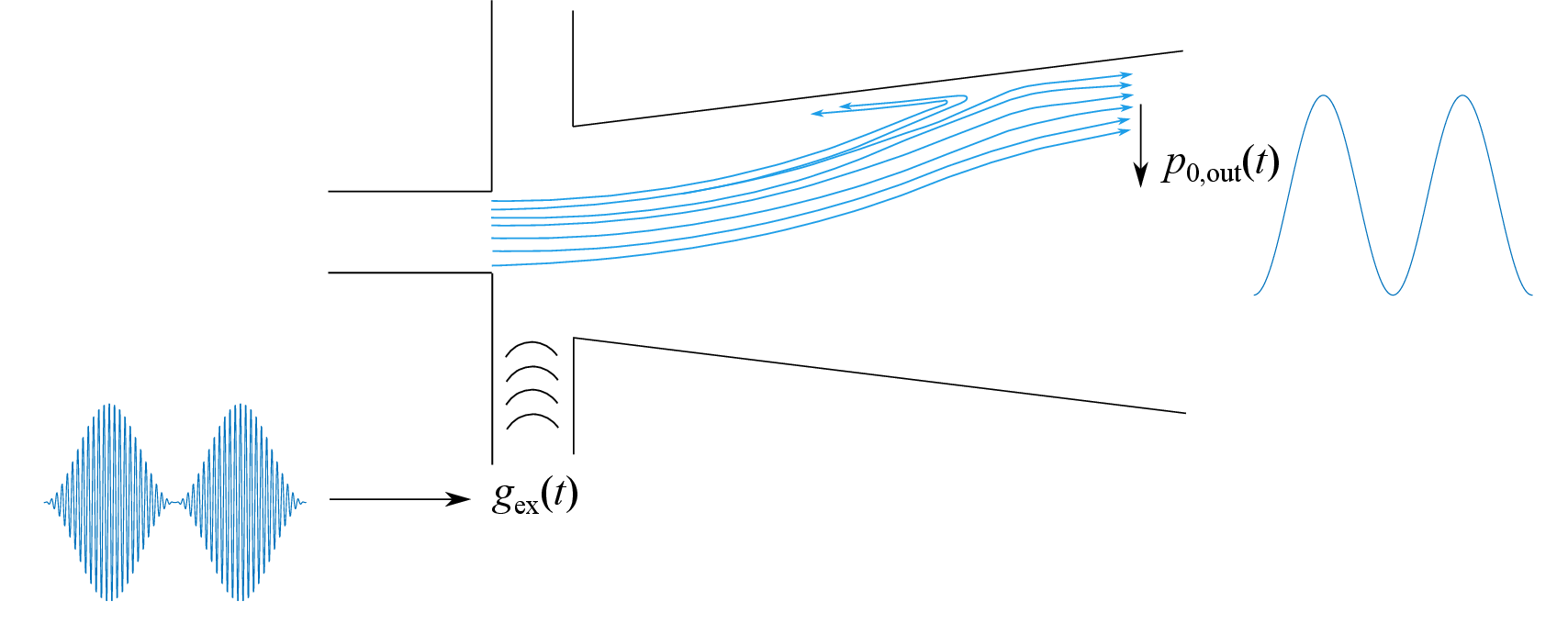}
\caption{\label{fig:AM demodulation process on device}Schematic of the shear layer demodulation process: the amplitude-modulated excitation, $g_{\mathrm{ex}}(t)$, produces a jet response at the modulation frequency, $f_\mathrm{m}$, observed in $p_{0,\mathrm{out}}(t)$.}
\end{figure}

A corresponding relationship is required between the experimental and model inputs. The model input is the time-varying component of the jet spread parameter, $\sigma_\sim$, whereas experimentally the jet is perturbed by varying the voltage applied to the audio amplifier driving the loudspeaker. The PIV results in {\S}\ref{sec:PIV results} demonstrate that acoustic excitation increases the jet spreading at the forcing frequencies most effective at displacing the jet from its attachment wall. To perturb this spreading dynamically, the amplitude of the carrier tone is modulated. Jet shear layers have been shown to demodulate amplitude-modulated acoustic excitation, such that the jet responds principally at the modulation frequency, $f_\mathrm{m}$~\cite{wiltse1993manipulation, nicholls2023shear}.
This demodulation process is illustrated in Fig.~\ref{fig:AM demodulation process on device}.
The voltage applied to the audio amplifier is therefore
\begin{equation}
\label{eq:AM signal ch4}
g_{\mathrm{ex}}(t) = g_\mathrm{c}(t)g_\mathrm{m}(t) = \sin(2{\pi}f_\mathrm{c}t)(A\,\sin(2{\pi}f_\mathrm{m}t)\,+\,B),
\end{equation}
where $f_\mathrm{c}$ is the carrier frequency and $f_\mathrm{m}$ is the modulation frequency. The constant component, $B$, establishes the mean excitation amplitude, while $A\sin(2\pi f_\mathrm{m}t)$ varies the excitation amplitude about this level and consequently produces a time-varying perturbation to the jet spreading. Since the jet demodulates the excitation, the dynamic response occurs at $f_\mathrm{m}$, and the input used to identify this response is therefore
\begin{equation}
\label{eq:modelling experiments system input}
u(t) \, = \, A\,\sin(2{\pi}f_\mathrm{m}t).
\end{equation}
As such, $f_\mathrm{c}$ is the carrier frequency used to influence the jet spreading, whereas $f_\mathrm{m}$ is the frequency at which the dynamic response of the jet is interrogated.
The dynamic jet response was identified by holding the carrier frequency at $f_\mathrm{c}=2500$ Hz and varying the modulation frequency, $f_\mathrm{m}$. The excitation signal in Eq.~(\ref{eq:AM signal ch4}) was applied with $B=20$\,mV and $A=20$\,mV, equivalent to a $4.9\,\mathrm{V}_\mathrm{RMS}$ tone driving the loudspeaker and approximately $3.0$\,W of acoustic power. The modulation frequency was increased from $f_\mathrm{m}=5$\,Hz in increments of $10$\,Hz until the response magnitude had passed through its roll-off. At each frequency and flow rate, the input and pressure response were recorded simultaneously for $10$\,s.
The experimental frequency response was estimated from the cross- and auto-spectral densities of the output and input signals, respectively,
\begin{equation}
\label{eq:transfer function estimation}
H_\mathrm{exp}(f_\mathrm{m})=\frac{S_{pu}(f_\mathrm{m})}{S_{uu}(f_\mathrm{m})},
\end{equation}
where $S_{pu}$ is the cross-spectral density between the voltage signal representing $p_{0,\text{out}}(t)$ and $u(t)$, and $S_{uu}$ is the auto-spectral density of $u(t)$.
The experimental transfer function relates the pressure transducer output voltage to the modulation voltage applied to the audio amplifier, and its magnitude is expressed as $20\log_{10}|H_\text{exp}|$, with a reference value of $1$\,V/V. Conversion of the pressure transducer voltage to pressure would introduce only a constant magnitude scaling and is therefore unnecessary for the present comparison.
The spectral densities were estimated using Welch's method \cite{welch1967use}, with a Hamming window of length equal to one fifth of the record length and an overlap of $50$\%, yielding nine segments for averaging. Reducing the window length by a factor of ten, yielding $99$ overlapping segments, had little discernible effect on the estimated frequency responses. The magnitude-squared coherence between the excitation and pressure response generally decreased at higher frequencies as the response magnitude rolled off. Decomposition of the pressure autospectral density into its coherent and incoherent components showed that this decrease was predominantly a consequence of attenuation of the forced response rather than an increase in the background pressure fluctuations. The frequency responses presented here are truncated at higher frequencies where the forced response becomes difficult to distinguish from the background fluctuations. At the roll-off frequencies subsequently used for comparison with the model, the magnitude-squared coherence exceeded $0.81$ for all flow rates investigated, with a mean value of $0.91$.

\begin{figure*}
\centering
	%
	\begin{subfigure}{0.48\textwidth}
	\centering
\includegraphics[width=\textwidth]{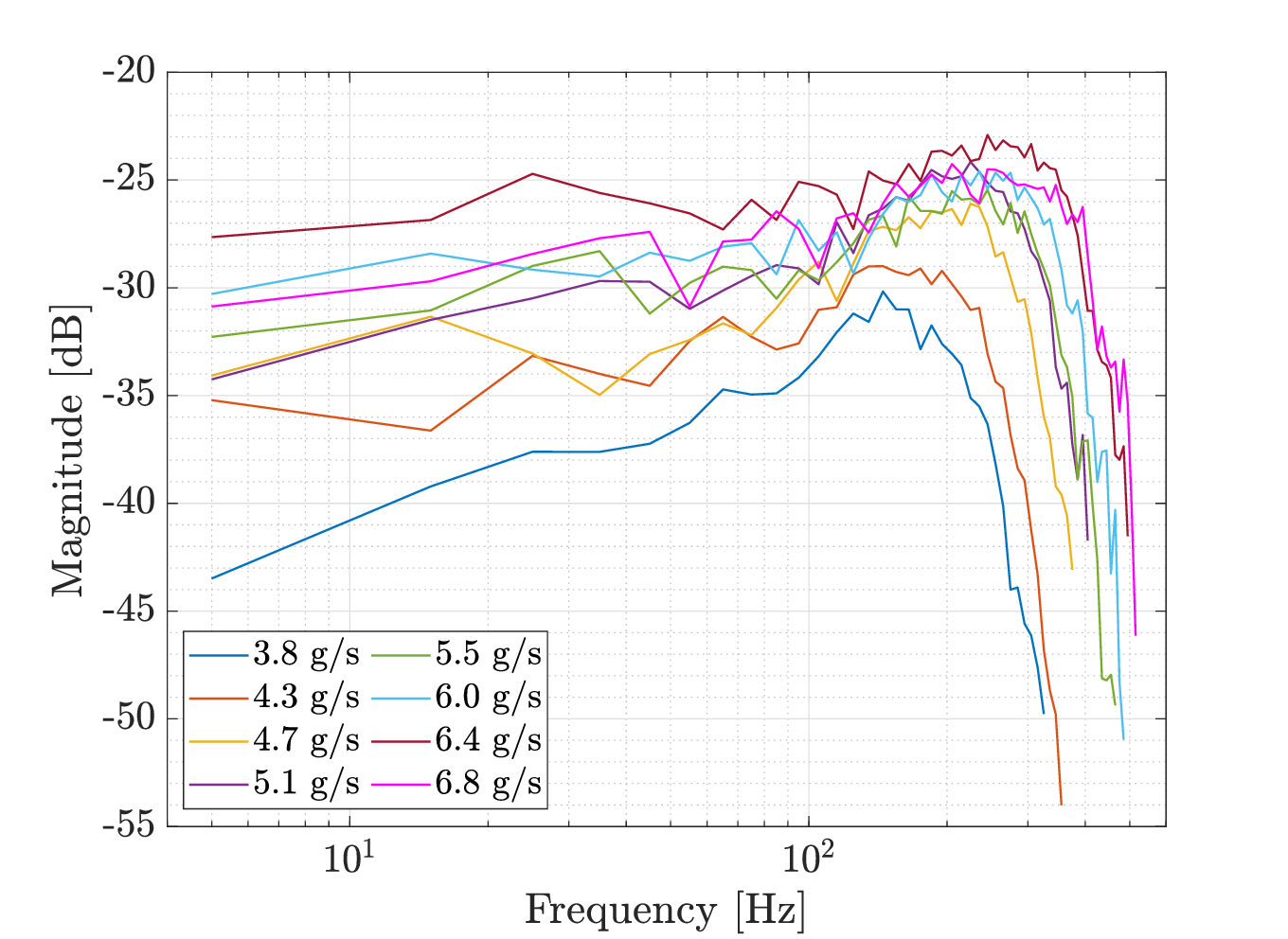}
\caption{\label{fig:dynamic responses experimental raw and corrected}Magnitude responses}
	\end{subfigure}
	%
		%
	\begin{subfigure}{0.48\textwidth}
	\centering
\includegraphics[width=\textwidth]{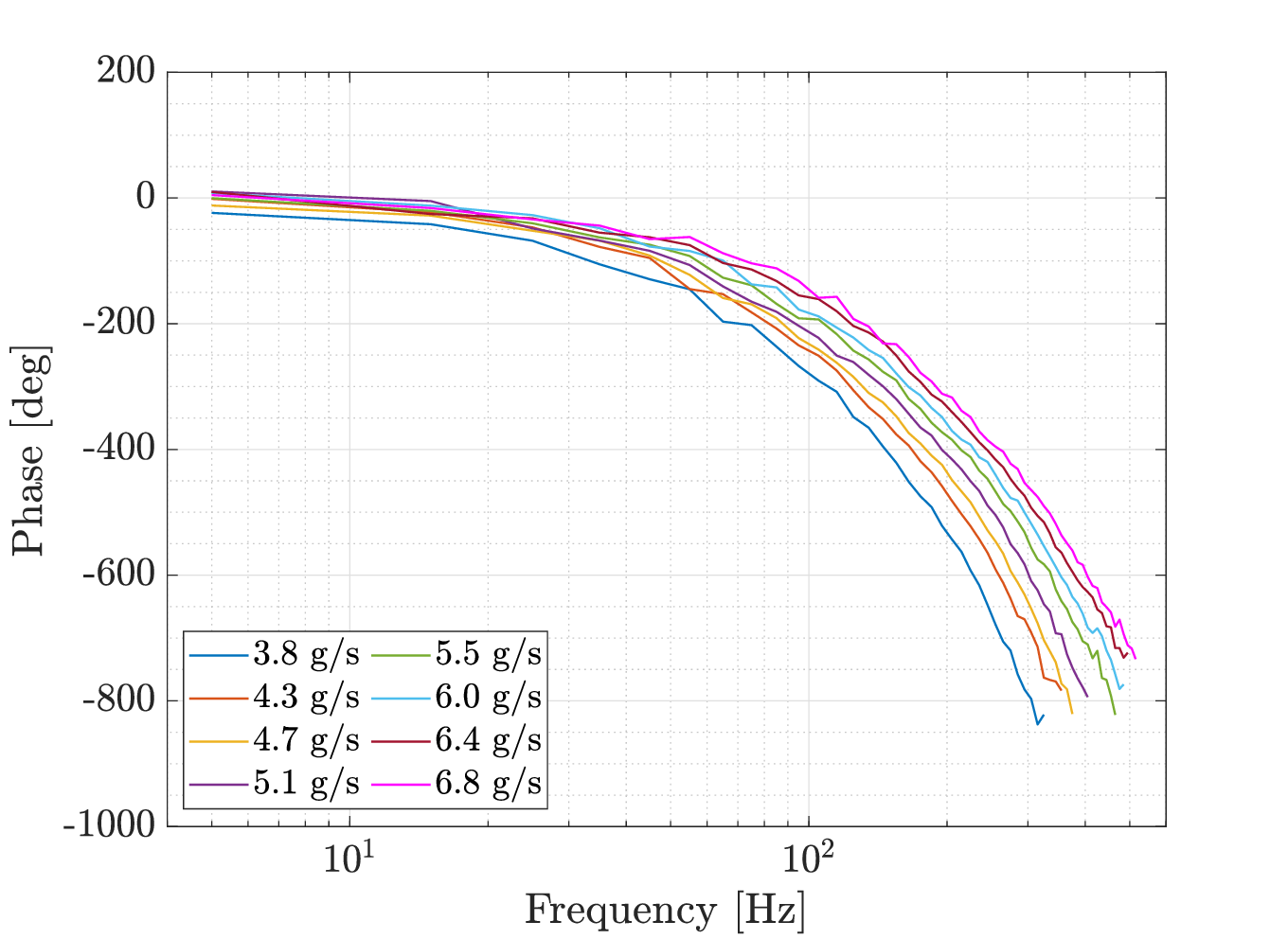}
\caption{\label{fig:dynamic responses experimental phase}Phase responses}
	\end{subfigure}
	\caption{\label{fig:dynamic mag and phase responses no ebars}Experimentally-determined dynamic responses: magnitude and phase.}
\end{figure*}

The resulting experimentally determined frequency responses are shown in Fig.~\ref{fig:dynamic mag and phase responses no ebars}.
The magnitude responses exhibit a clear roll-off, with the characteristic roll-off frequency increasing systematically with mass flow rate. The low-frequency response magnitude also generally increases with flow rate. The phase lag decreases with increasing flow rate, consistent with both an increasing characteristic frequency and a reduction in the transport time between the acoustically perturbed region and the downstream pressure probe.

The model described in \cite{nicholls2023analytical} was evaluated at each of the experimental flow rates.
The jet spread parameter, $\sigma$, describes the rate at which the jet width increases with streamwise distance in the G\"{o}rtler profile as a consequence of entrainment. Smaller values of $\sigma$ correspond to greater spreading and hence greater entrainment. It was set to the free jet value, $\sigma = 7.7$ \cite{reichardt1942}, in \cite{nicholls2023analytical}, but as shown in {\S}\ref{sec:Effect of acoustic excitation}, its value was determined to depend on the effectiveness of the acoustic excitation; the unexcited value was found to be $\sigma = 10.6$, in line with the measurements in the literature that are discussed in {\S}\ref{sec:Discussion of sigma Chapter 4}.
For the purpose of evaluating the model for comparison with the experimental data in Fig.~\ref{fig:dynamic mag and phase responses no ebars}, the spread parameter is sampled from a normal distribution with a mean of $10$ and a standard deviation of $1$, truncated at $8$ and $12$. This uncertainty is propagated through the Monte Carlo analysis alongside that of the other uncertain model parameters.
Except where stated otherwise, the nominal parameter values and probability distributions used in the Monte Carlo analysis were taken from \cite{nicholls2023analytical}. Two hundred Monte Carlo runs were completed.

\begin{figure*}
\centering
	%
	\begin{subfigure}{0.49\textwidth}
	\includegraphics[width=\textwidth]{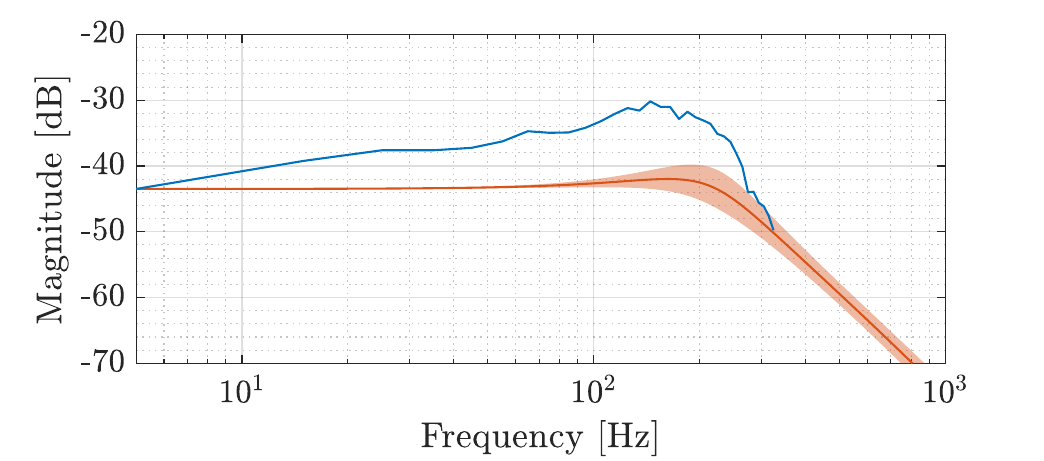}
	\caption{\label{fig:dynamic response 180 slpm ebars}3.8 g/s}
	\end{subfigure}
	\begin{subfigure}{0.49\textwidth}
	\includegraphics[width=\textwidth]{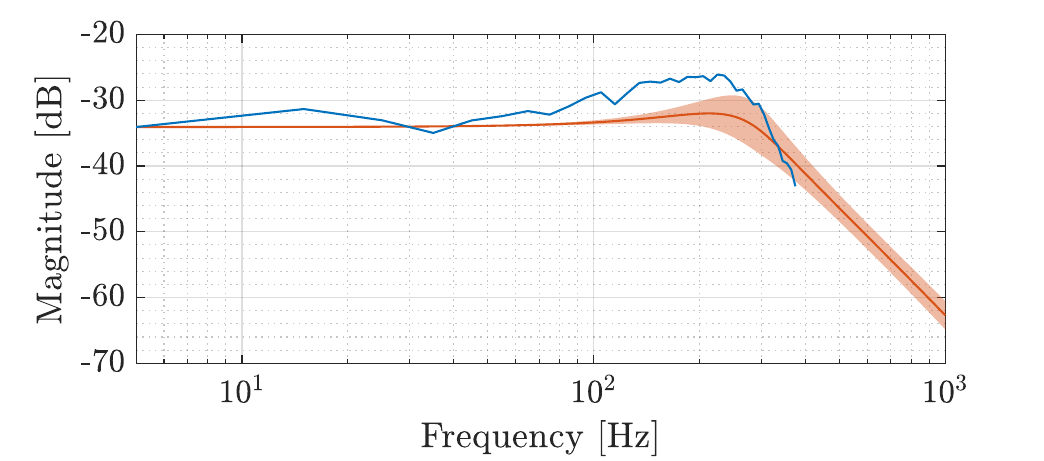}
	\caption{\label{fig:dynamic response 220 slpm ebars}4.7 g/s}
	\end{subfigure}
	\begin{subfigure}{0.49\textwidth}
	\includegraphics[width=\textwidth]{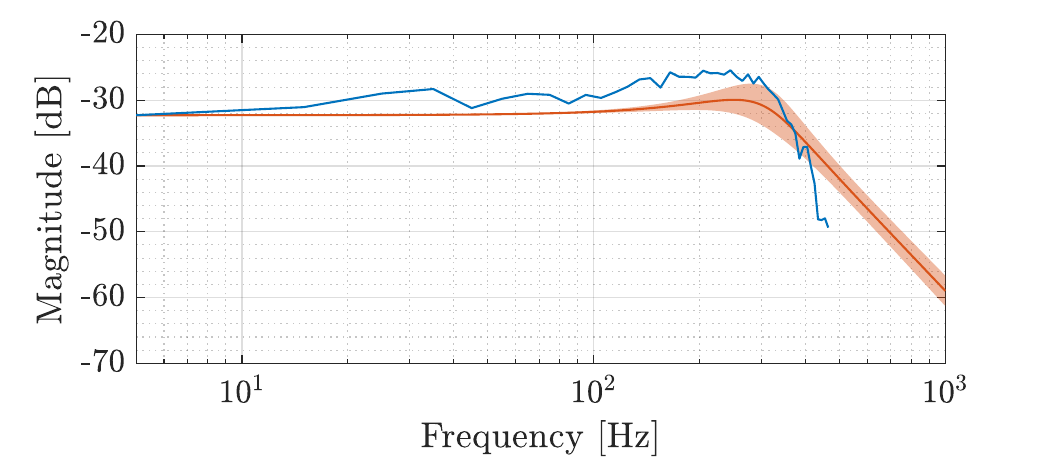}
	\caption{\label{fig:dynamic response 260 slpm ebars}5.5 g/s}
	\end{subfigure}
	\begin{subfigure}{0.49\textwidth}
	\includegraphics[width=\textwidth]{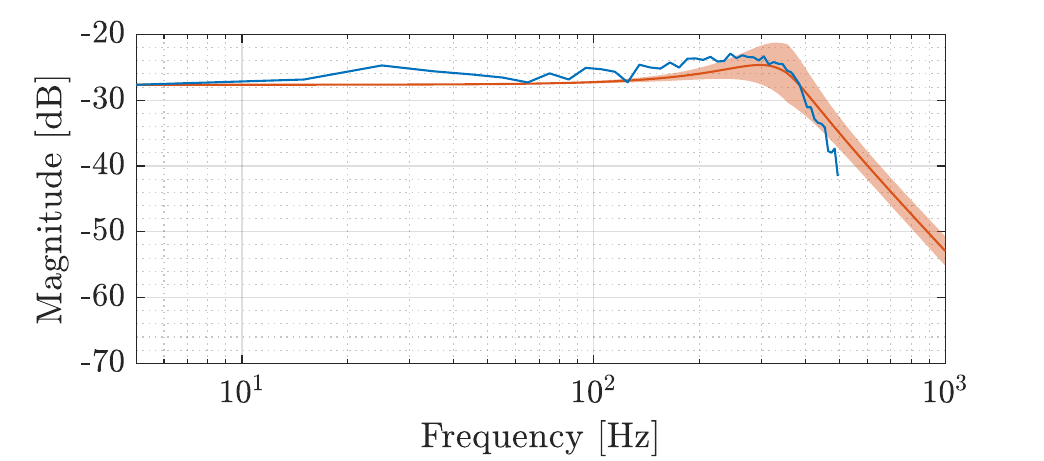}
	\caption{\label{fig:dynamic response 300 slpm ebars}6.4 g/s}
	\end{subfigure}
	\caption{\label{fig:frequency responses at different flow rates}Dynamic jet responses: experimentally determined transfer function magnitude (blue) and model response (red), with model sensitivity region (red, shaded).}
\end{figure*}

Although both the model and experimental results can be expressed as frequency responses, their absolute magnitudes are not directly comparable because they relate different physical input and output quantities. The model describes the response of the jet angle, $\theta$, to a perturbation in the jet spread parameter, $\sigma_\sim$, whereas the experimental transfer function describes the response of the downstream total pressure, $p_{0,\mathrm{out}}$, to the modulation amplitude applied to the audio amplifier. The relationships between the respective model and experimental inputs and outputs are assumed to introduce a frequency-independent magnitude scaling. The aim is to assess the frequency dependence of the responses rather than their absolute gain, which is not predicted by the present comparison.
In particular, the characteristic roll-off frequency provides a measure of the dynamic time scale that can be compared directly between the model and experiment. To compare the response shapes, the model magnitude response at each flow rate was shifted vertically to coincide with the corresponding experimental response at the lowest measured modulation frequency, $f_\mathrm{m}=5$\,Hz. This adjustment changes only the magnitude scaling and does not alter the predicted roll-off frequency or any other frequency-dependent feature of the model response. The resulting comparisons are shown in Fig.~\ref{fig:frequency responses at different flow rates}, where the shaded sensitivity region corresponds to one standard deviation of the ensemble of model predictions.
The experimentally-measured phase response includes the transport delay between the region in which the flow is perturbed by the loudspeaker and the downstream pressure probe. This delay is not represented by the model and is sufficiently uncertain that removing its contribution would not yield a reliable phase comparison. The model and experimental phase responses are therefore not compared.
%

\begin{figure*}
\centering
	\begin{subfigure}{0.47\textwidth}
	\includegraphics[width=\textwidth]{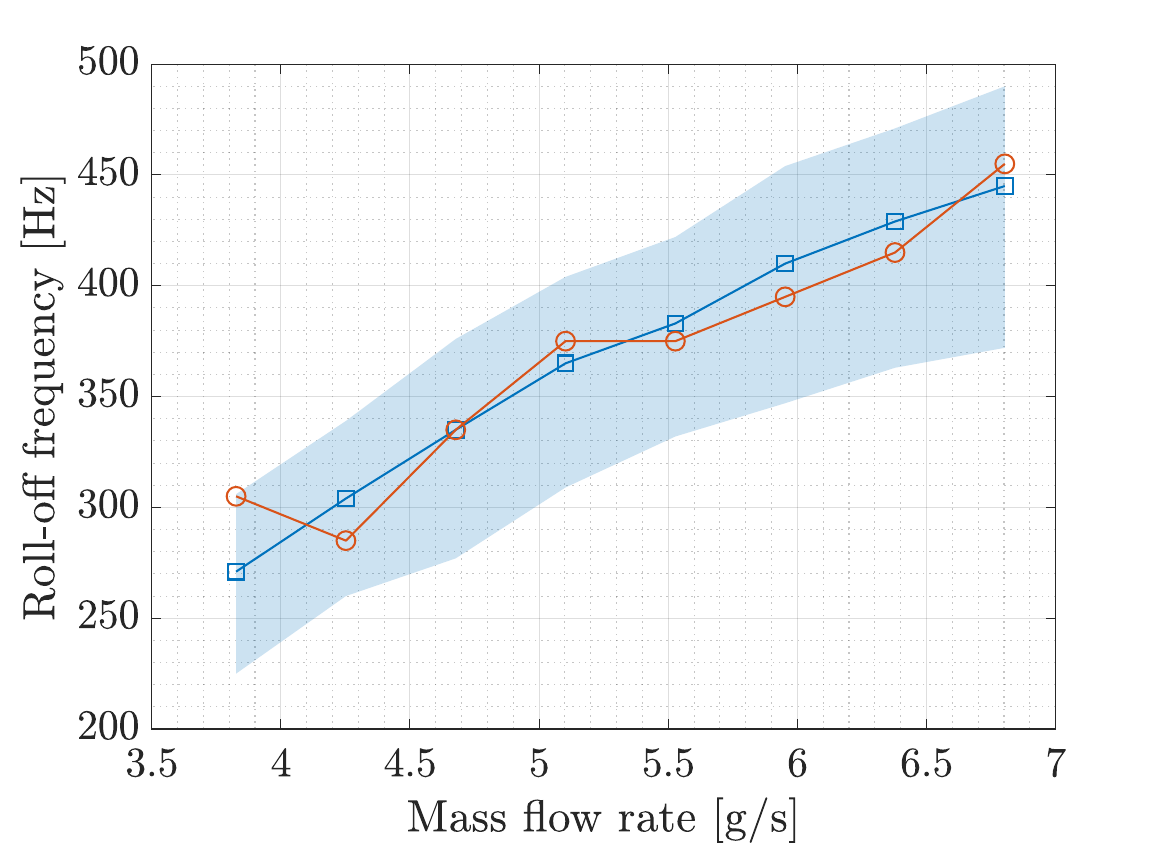}
	\caption{\label{fig:roll-off vs flow rate, sigma = 10}Dimensional frequency}
	\end{subfigure}
	\begin{subfigure}{0.505\textwidth}
	\includegraphics[width=\textwidth]{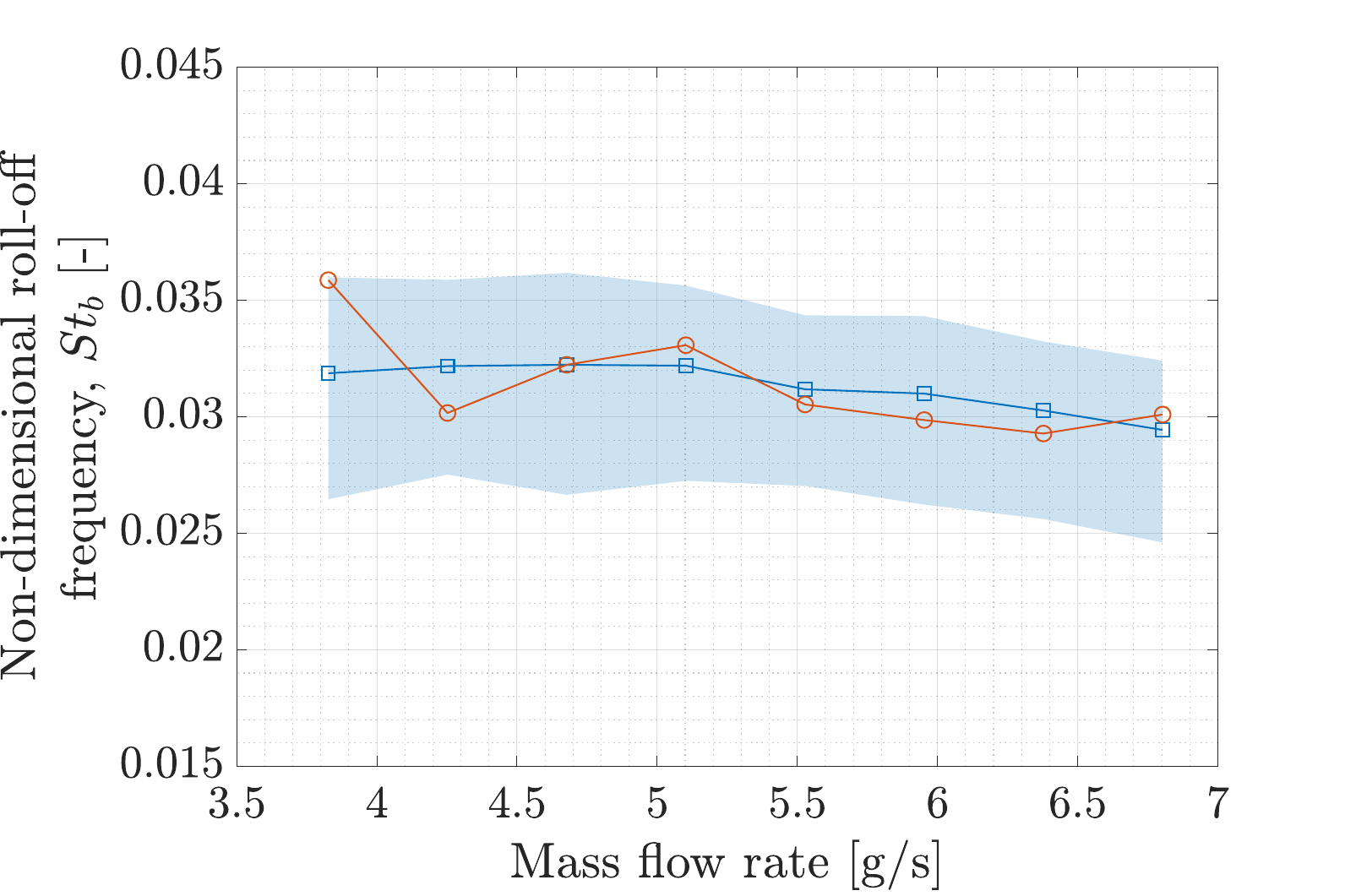}
	\caption{\label{fig:non-dim roll-off vs flow rate, sigma = 10}Strouhal number, $St_b = fb/U$}
	\end{subfigure}
	\caption{\label{fig:roll-off vs flow rate}Dynamic response roll-off frequency vs flow rate: experiment roll-off frequency (red) and model roll-off frequency (blue), with sensitivity region (blue, shaded), for both dimensional and non-dimensional frequency.}
\end{figure*}

The agreement between the model and the experiment in Fig.~\ref{fig:frequency responses at different flow rates} improves with increasing flow rate. The model generally exhibits greater damping than the experimental responses, although the extent of the resonant peak is captured well at the highest flow rate presented. The role of the shape factor, $\kappa$, in determining the model damping is discussed further in {\S}\ref{sec:shape factor}.
To quantify the frequency dependence of the responses, the roll-off frequency was defined as the nearest measured frequency at which the magnitude had decreased by \(3\)\,dB relative to its low-frequency value (the $5$\,Hz bin for the experimental data). The resulting roll-off frequencies are plotted against mass flow rate in Fig.~\ref{fig:roll-off vs flow rate} for both the experimental and model responses, which show good agreement.
%
The roughly linear increase of the dimensional roll-off frequency with respect to flow rate results in an approximately constant Strouhal number.
The slight decrease in Strouhal number in the experimental data also appears to be captured by the model.

The roll-off frequencies in Fig.~\ref{fig:roll-off vs flow rate} are substantially lower than the carrier frequency of $2500$\,Hz used to excite the jet. Similarly, evaluating the model at the mass flow rate used in the PIV experiments gives a nominal roll-off frequency of approximately $100$\,Hz, well below the forcing frequency of $541$\,Hz for which the flapping motion is shown in Fig.~\ref{fig:phase average flow fields 541 Hz}. This separation of time scales supports the modelling approach in which the response of the jet to the carrier frequency is accounted for through its effect on the time-averaged flow field, rather than by explicitly resolving the flapping motion. The model instead describes the bulk jet response to variations in the amplitude of the excitation.
\section{Discussion}
\label{sec:Discussion}
\subsection{Radius of curvature}
\label{sec:Operating points}
\begin{figure*}
\centering
	\begin{subfigure}{0.48\textwidth}
\includegraphics[width=\textwidth]{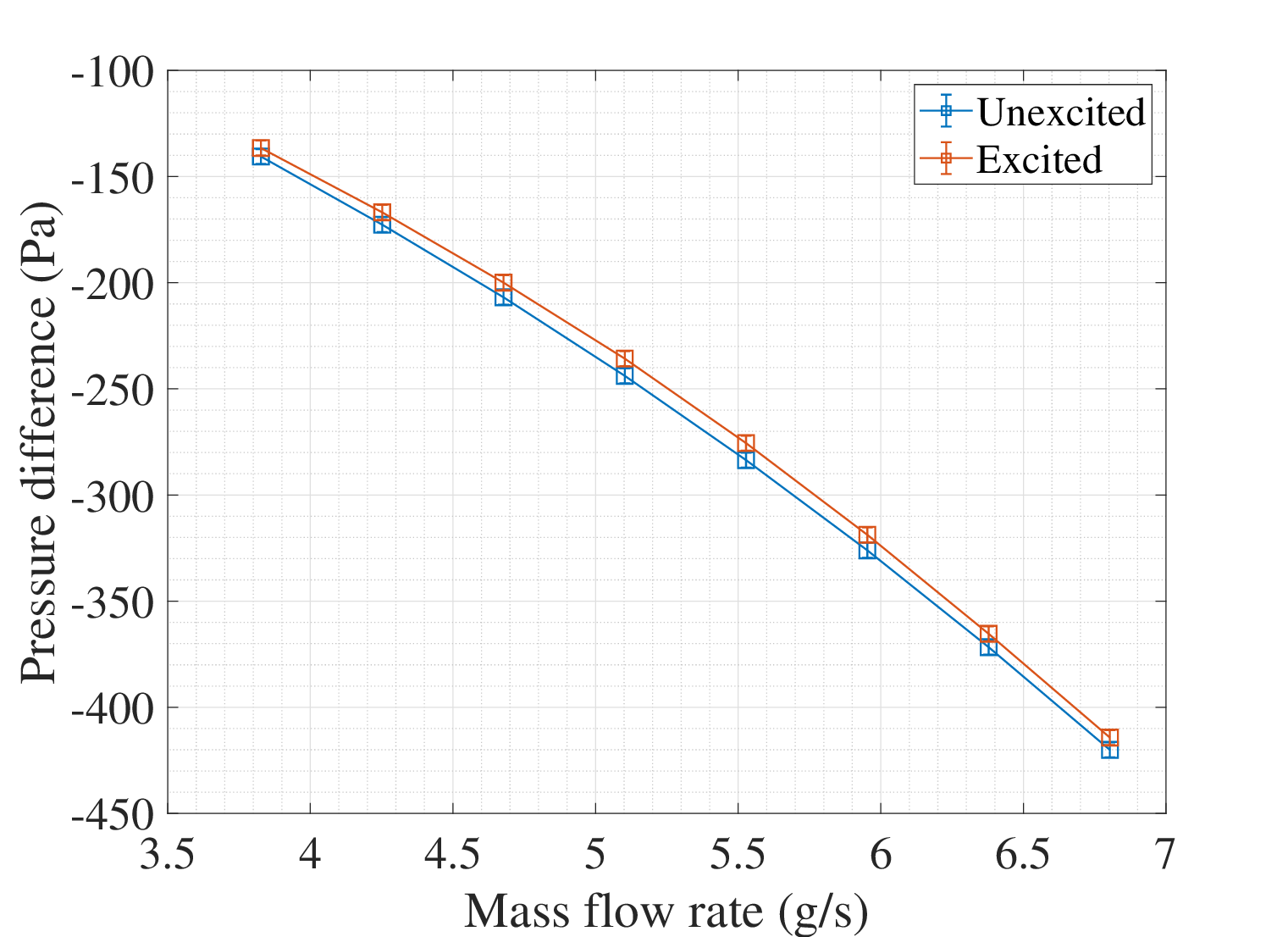}
\caption{\label{fig:Delta P unexcited and unexcited errorbars}Pressure difference across jet vs flow rate: Excited with 20 mV, 2500 Hz tone (red), and unexcited (blue).}
\vspace{3mm}
	\end{subfigure}
	\hspace{1em}
	\begin{subfigure}{0.48\textwidth}
\includegraphics[width=\textwidth]{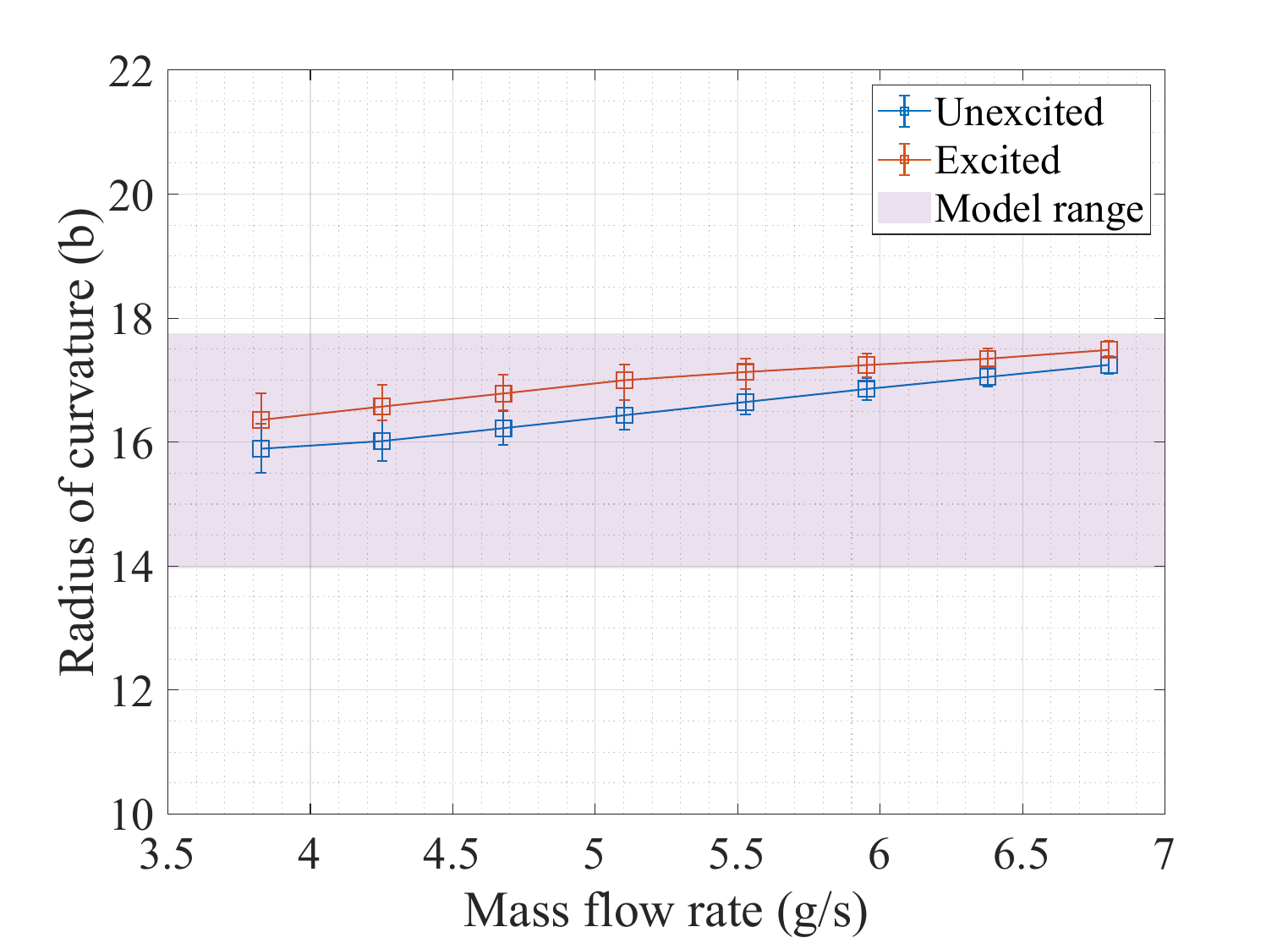}
\caption{\label{fig:R excited and R unexcited vs FR}Radius of curvature, $R$, calculated from ${\Delta}p$ data: excited (red) and unexcited (blue) values, and range of $R$ values used for model operating points (purple, shaded).}
	\end{subfigure}
	\caption{\label{fig:pressure difference and radius of curvature excited and unexcited}Pressure difference across the jet and corresponding radius of curvature, under both excited and unexcited conditions.}
\end{figure*}

The operating points for model linearisation are determined from various uncertain parameters including the radius of curvature, $R$, which was obtained in \cite{nicholls2023analytical} from data in the literature \cite{bourque1960reattachment, sawyer1960flow}. Uncertainty in the steady state radius of curvature consequently influences the predicted dynamic response.
The radius of curvature can also be estimated experimentally from the steady-state jet curvature equation in Eq.~(\ref{eq:steady state Euler equation}),
where $\Delta p=p_{\mathrm{B1}}-p_{\mathrm{B2}}$ is obtained from the static pressure measurements on either side of the jet. The measured pressure differences and the corresponding values of $R$ are shown in Fig.~\ref{fig:pressure difference and radius of curvature excited and unexcited}.
Note that the excitation signal for these measurements consisted of the carrier tone only,
\begin{equation}
\label{eq:steady excitation constant part of modulation input for measuring Pb1 and Pb2 in steady state}
u \, = \, B\,\text{sin}\left(2{\pi}f_\text{c}t\right),
\end{equation}
where $B = 20$\,mV.
The radii calculated from the pressure measurements lie within the range used for the model at all mass flow rates, under both unexcited and excited conditions. This provides experimental support for the value of $R$ used to define the model operating points.

However, the interpretation of this result requires some care because the pressure difference is inferred from measurements at discrete locations, whereas the model assumes that the pressure on each side of the jet is spatially uniform. The PIV measurements in Fig.~\ref{fig:jet centreline arc assessment} show that the local jet curvature varies substantially with streamwise position. Spatial variation of the pressure field is therefore also expected, particularly as the jet approaches and interacts with the attachment wall. In addition, the static pressure measurements are taken at positions $\pm b$ from the device centreline, so any non-uniformity of pressure gradient across the transverse extent of the jet is not represented explicitly by the lumped pressures used in the model.

It should also be noted that the diverging channel outlet condition in the PIV experiments differs from that used in the time-resolved pressure measurements because, in the former, a plate was added to seal the end plane of the channel, and the flow instead exits via a $4b = 20$\,mm diameter port at the downstream end of the top plate as described in {\S}\ref{sec:experimental setup for model validation}. The back-pressure induced by this restriction was not measured, and while it was believed to be small, it may have had a measurable effect on the steady-state jet position.

The radius of curvature has been shown through dimensional analysis to depend principally on the setback distance, $D$, and the wall incline angle, $\alpha$ \cite{bourque1960reattachment,sawyer1960flow}. The dependence on mass flow rate observed in Fig.\,\ref{fig:pressure difference and radius of curvature excited and unexcited} is therefore a secondary effect that could be an artefact of the measurement used. Figure~\ref{fig:pressure difference and radius of curvature excited and unexcited} also shows that the effect of excitation is a weakening of the attachment strength, as indicated by a reduction in $|{\Delta}p|$ and an associated increase in $R$.

Overall, these results support the use of the literature-derived radius of curvature to establish the operating points for model linearisation, despite the limitations of representing the spatially varying curvature and pressure field by lumped quantities. The good agreement between the predicted and experimentally determined roll-off frequencies in Fig.~\ref{fig:roll-off vs flow rate} further suggests that this representation is adequate for capturing the characteristic time scale of the bulk jet dynamics over the range of flow rates investigated.

\subsection{Spread parameter, $\sigma$}
\label{sec:Discussion of sigma Chapter 4}
The value of the spread parameter should depend on the rate of entrainment: smaller values of $\sigma$ correspond to larger entrainment rates. Reichardt \cite{reichardt1942} suggested that a free jet should take $\sigma = 7.7$, which was based on experimental data from a plane jet. Kirshner \& Katz \cite{kirshner2012design} suggested that the value of $\sigma$ depends on the shape of the plenum from which the jet emerges. A plenum that encourages the production of large scale structures will result in a jet that spreads more and $\sigma$ may be lower than $7.7$. On the other hand, if the plenum is designed to avoid the production of turbulence, the value of $\sigma$ may exceed $7.7$, which corresponds to less jet spreading. In both Bourque \& Newman \cite{bourque1960reattachment} and Sawyer \cite{sawyer1960flow}, the setback distances considered were larger than in this paper. Neither of these studies considered the combination of an inclined and setback wall---Sawyer only considered a setback, while Bourque \& Newman considered each separately. For Bourque \& Newman's setback-only case, they found that $\sigma = 12$ gave the best fit to the data.
Sawyer \cite{sawyer1960flow} suggested $\sigma \approx 10$ gave the best description of the development of the velocity profile between the two measured stations. However, Sawyer also reported that $\sigma = 15$ gave the best results in terms of predicting the recirculated momentum (and therefore bubble pressure) and the attachment length. He concluded that $\sigma = 15$ was most appropriate for modelling purposes and that the discrepancy arose from the collective errors in the various assumptions made in the analysis. In a later paper, Sawyer \cite{sawyer1963two} accounted for the difference in entrainment on either side of the jet and concluded that an overall spread factor of $\sigma = 7.7$ gave the best results when the attached side value exceeded the unattached side value.
For Bourque \& Newman's inclined wall, neither of their attachment models fit the data as well for a single value of $\sigma$, although it was suggested that the value is unlikely to stray far from $7.7$. The values of $\alpha$ used in Bourque \& Newman \cite{bourque1960reattachment}, the wall incline angle, were all greater than $30^\text{o}$, which is larger than the $\alpha = 6^\text{o}$ used in the present work. Lush \cite{lush1967investigation,lush1968theoretical} suggested that $\sigma$ should lie in the range  $7.7 \,\leq\, \sigma \,\leq \, 14$, while Goto \& Drzewiecki \cite{goto1972analytical} used $\sigma = 10$. Epstein \cite{epstein1971theoretical} suggested that $\sigma$ depends on the aspect ratio ($AR$) of the jet. For $AR = 1$, he found that $\sigma = 31.5$ gave the best fit for attachment distance, which was for smaller setback values with $D/b \,\leq\, 1$.
Chang \cite{chang1978dynamic} considered a device with $AR = 3.1$ and  found that $\sigma = 10.5$ gave the best fit to the measured velocity profile. In the present work, the value obtained from fitting the G\"{o}rtler profile to the unexcited flow field data in Fig.\,\ref{fig:Gortler profile fit and residuals} was $\sigma = 10.6$, and the lowest values found using the most effective forcing at around $550$\,Hz were around $\sigma = 8.2$.

Given the range of values reported in the literature for reattaching jets, and in particular the values reported by Sawyer \cite{sawyer1960flow}, Goto \& Drzewiecki \cite{goto1972analytical} and Chang \cite{chang1978dynamic}, $\sigma = 10$ is considered a more appropriate nominal value than the free-jet value of $\sigma = 7.7$ adopted in the original model.
This choice is supported by the present PIV measurements, although the experimentally determined value of $\sigma = 10.6$ is not necessarily representative of the conditions of the time-resolved pressure experiments, which were conducted at higher mass flow rates and with a non-zero mean level of acoustic excitation. The latter would be expected to reduce $\sigma$ relative to its unexcited value. Rather than attempting to determine a precise value of $\sigma$ for these conditions, a literature-based nominal value of $10$ is adopted, with its uncertainty accounted for in the Monte Carlo analysis.

The use of $\sigma = 10$ results in good agreement between the predicted and experimentally determined roll-off frequencies. The model was also evaluated using the free-jet value, $\sigma = 7.7$, which produces a trend of roll-off frequency vs mass flow rate that has approximately the same slope but a vertical offset relative to the experimental values. However, it should be noted that the offset can be eliminated with $\sigma=7.7$ by reducing the radius of curvature to the bottom of the uncertainty range in the model (Fig.~\ref{fig:R excited and R unexcited vs FR}). It has already been demonstrated that the use of a lumped element with a single radius of curvature is an oversimplification of the spatial variation in curvature that is observed in Fig.~\ref{fig:jet curvature PIV and model}. Since PIV data are not available at the conditions of time-resolved pressure experiments to estimate $\sigma$, it is not clear that the combination of $\sigma=10$ and the nominal radius of curvature from the literature estimate is more appropriate than smaller values of both $\sigma$ and $R$.

Some excitation frequencies below $500$\,Hz show a reduction in spreading, which, based on detailed inspection of the velocity profiles, appears to be a small but real effect rather an artefact of the optimisation procedure. A reduced spreading under excitation is possible if the vortices shed at the forcing frequency produce less turbulent mixing than the natural structures that roll-up in the shear layer. Similar behaviour has been observed by Samimy \textit{et al.}~\cite{samimy2018excitation}, who showed that excitation can reduce jet spreading at a significant range of downstream stations at some excitation frequencies. However, this tended to be frequencies above the natural jet instabilities, specifically $1.45 < St < 3.04$, while the strongest response was around $St = 0.27$. In the present work, the range of reduced spreading is $0.08 < St_{b} < 0.13$ while the maximum spreading was achieved between $0.15 < St_{b} < 0.17$. It should be noted that Samimy \textit{et al.}~\cite{samimy2018excitation} considered an axisymmetric jet with axisymmetric forcing by localised arc filament plasma actuator (LAFPA) actuators with a relatively low duty cycle square wave, rather than the reattaching planar jet with sinusoidal transverse forcing by a loudspeaker considered here. Interestingly, the frequencies associated with the reduced spreading in the present work still show a small but measurable transverse displacement of the jet centreline, which is not explained by the model.
\subsection{Shape factor, $\kappa$}
\label{sec:shape factor}
The model contains a shape factor, $\kappa$, which is applied to the damping term of the unsteady jet curvature equation in Eq.~(\ref{eq:unsteady jet curvature}). The shape factor initially took the range of values $1/5 \leq \kappa \leq 5$ in \cite{nicholls2023analytical}, before being restricted to $2.2 \leq \kappa \leq 5$ with a mean value of $\kappa = 3.6$. This choice was guided by the requirement that the linearised systems should be asymptotically stable to match the physical system; small values of $\kappa$ produced unstable linearised dynamics. The effect of $\kappa > 1$ is an increase in the damping, without which the system produces overly-resonant responses relative to the experimental data. The effect of reducing $\sigma$, which corresponds to more spreading, also increased the damping. It is therefore possible to move towards the correct damping level with $\kappa = 1$ and a much smaller value of $\sigma$. It is not possible to distinguish between these two degrees of freedom, although the discussion in {\S}\ref{sec:Discussion of sigma Chapter 4} suggests that the spread factor should not be decreased significantly further. In practice, the shape factor acts as an empirical correction to the system damping. The degree to which the damping is captured has not been a focus of the assessment of the model because the primary model objective is to estimate the roll-off frequency.
%
%
%
\subsection{Jet flapping and entrainment}
\label{sec:Phase-averaged jet response}
The phase-averaged jet response in Fig.~\ref{fig:phase average flow fields 541 Hz} revealed that the jet responds to the forcing with an transverse, antisymmetric flapping motion.
Fitting the G\"{o}rtler profile to the time-averaged data obtained under excitation implicitly assumes that the spreading is linked to a particular rate of entrainment. It is therefore possible that the fitted values of $\sigma$ overestimate the entrainment rate in the model while still capturing the time-averaged velocity profile.
\citetnum{raman1993flip}{Raman \textit{et al.}} showed that the flapping jet in a fluidic oscillator did not entrain a greater mass flow rate compared with a steady jet, in spite of the time-averaged data exhibiting greater spreading. More recently, Conversely, in more recent work on a similar device, \citetnum{gaertlein2014time}{Gaertlein \textit{et al.}} found that the flapping jet did entrain a greater mass flow rate than the steady jet. The flip-flop nozzle introduced by Viets \cite{viets1975flip} produces a flapping jet with the specific intention of enhancing time-averaged mixing relative to a steady jet.
Clearly, it is not possible for the G\"{o}rtler profile (which is for a statistically steady turbulent jet) to capture both the time-averaged profile and entrainment rate if there is a discrepancy as a result of the flapping motion. Access is limited to a single plane of measurements in the present work, so that it is not possible to evaluate the entrained mass flow rate, for which three-dimensional knowledge of the velocity profile is required to reach a conclusive verdict. For this reason, the spread parameter was determined by fitting the G\"{o}rtler profile to the time-averaged velocity data.

The distinction between time-averaged spreading and entrainment is important for the model because the G\"{o}rtler profile is used not only to describe the jet velocity distribution but also to determine the rate at which fluid is entrained from the recirculation bubbles. The agreement between the predicted and measured bulk jet dynamics suggests that the use of the G\"{o}rtler profile is adequate for the present modelling purposes, although the relationship between spreading and entrainment under excitation remains to be validated directly.
%
%
%
\section{Summary and conclusions}
\label{sec:summary}
This paper has described the experimental validation of an analytical model developed in \cite{nicholls2023analytical}. The model describes the dynamics of a reattaching jet that resembles the core of a fluidic device, and consists of a set of nonlinear equations that were linearised to produce a fourth-order state-space system. The jet was assumed to take the G\"{o}rtler velocity profile and the acoustic excitation was modelled as a time-varying jet spread parameter.
To validate the model, an experiment was set up where a jet issued from a nozzle into a setback, diverging channel and attached to one of the two side-walls.

PIV experiments were performed to gather data for the purpose of validating the proposed effect of the acoustic excitation from the unattached side of the jet on the time-averaged flow field, as well as to substantiate assumptions made by the model. The excitation frequencies tested corresponded to $St_b = 0.08$--$0.22$, with those most effective at producing a jet response in the range $St_b = 0.14$--$0.16$.
At the most effective excitation frequencies, the jet was displaced away from its attachment wall and exhibited increased time-averaged spreading.
Examination of the phase-averaged response at one of these frequencies, $541$\,Hz ($St_b=0.15$), showed that the jet underwent a transverse, antisymmetric flapping motion.
A vortex was observed to roll up and convect downstream along the unattached side of the jet, while the attached side shear layer was not broken up to the same degree. At the less effective excitation frequency of $801$\,Hz ($St_b = 0.22$), the response was qualitatively similar, but the flapping motion was weaker and the vortex roll-up less coherent. Results published previously using the same test section under similar conditions revealed that the response to forcing on the attached side was indistinguishable from that to forcing on the unattached side \cite{nicholls2023reattaching}, which supports the conclusion that the difference in the response of the attached and unattached side shear layers is a consequence of the asymmetry of the mean flow, and that the larger space available on the unattached side results in a stronger response. This supports the approach taken in the model \cite{nicholls2023analytical} of using an unsteady differential jet spread parameter to capture the effect of the forcing.
However, the assumed relationship between the increased time-averaged spreading of the flapping jet and its time-averaged entrainment rate remains to be validated directly.

The time-averaged flow field data showed that the G\"{o}rtler velocity profile provides a good approximation of the developed jet velocity profile before the influence of the attachment wall becomes significant.
The spread parameter obtained for the unexcited jet, $\sigma=10.6$ (with uncertainty bounds $10 < \sigma < 11.8$ resulting from the uncertainty in the mass flow rate), is in good agreement with values reported in the literature for reattaching jets, but exceeds the free-jet value of $\sigma=7.7$ used in the original model. These findings support the use of a nominal value of $\sigma=10$, consistent with previous studies of reattaching jets, which also yields better agreement between the predicted and experimentally determined roll-off frequencies.

It was demonstrated that there is a strong correlation between the amount of jet spreading under excitation and the transverse position of the jet in the channel; the correlation coefficient between the jet spread parameter, $\sigma$, and the transverse position of the jet centreline was found to be $r=-0.74$ across the excitation frequencies tested.
Excitation at lower Strouhal numbers ($0.08<St_b<0.12$) was found to reduce the time-averaged jet spreading while still producing a small transverse displacement away from the attachment wall, a behaviour that is not explained by the present model.
The strong correlation between the jet position and the dynamic pressure inferred from the PIV measurements supports the use of the downstream total pressure measurement as a proxy for jet position, although its validity under dynamic conditions was not assessed.

A pitot probe was positioned at this location and time-resolved pressure measurements were used to determine the frequency response of the jet to amplitude-modulated acoustic excitation, making use of the shear layer demodulation property demonstrated by Wiltse \& Glezer \cite{wiltse1993manipulation}. The carrier frequency of $2.5$\,kHz corresponded to $St_b = 0.17$--$0.30$ for the range of mass flow rates investigated, $3.8$--$6.8$\,g/s.
Since the model and experimental frequency responses relate different physical input and output quantities, and the experimental response includes a transport delay not represented by the model, the comparison focused on the frequency dependence of the response magnitudes rather than their absolute values or the phase responses.
The roll-off frequencies showed good agreement across the range of flow rates tested, although the uncertainty in the model predictions is relatively large. The approximately linear increase in roll-off frequency with mass flow rate corresponds to a non-dimensional roll-off frequency of $St_b\approx0.032$. The slight decrease in this Strouhal number with increasing flow rate was also captured by the model. The separation between the carrier and roll-off frequencies supports the modelling approach of accounting for the flapping motion through its effect on the time-averaged flow field.

The shape factor, $\kappa$, introduced in the original model to increase the damping and ensure stability of the linearised system, generally results in more heavily damped responses than those observed experimentally, although better agreement is achieved at the highest flow rate presented. Nevertheless, the good agreement in the roll-off frequencies suggests that the model captures the characteristic time scale of the bulk jet dynamics.

The model achieves this level of agreement despite some significant simplifying assumptions. In particular, although the PIV measurements revealed substantial spatial variation in the jet curvature, the radii of curvature inferred from static pressure measurements lay within the range established from the literature at all mass flow rates, under both excited and unexcited conditions. This supports the approach of using a single, literature-derived radius of curvature to determine the operating points for model linearisation.
Similarly, the present PIV measurements support the use of a spread parameter consistent with values reported in the literature for reattaching jets. The good agreement achieved using literature-supported values of both $R$ and $\sigma$ demonstrates that the characteristic time scale of reattaching jet dynamics can be predicted from knowledge of the device geometry and flow conditions alone. The model therefore provides a means of estimating the achievable response bandwidth of a fluidic valve and informing controller design without the need for prior experimental characterisation of the device.
\section*{Acknowledgments}
This work was supported by the Aerospace Technology Institute grant Powerplant Integration of Novel Engine Systems (PINES), UKRI project reference 113263, \href{https://gtr.ukri.org/projects?ref=113263}{https://gtr.ukri.org/projects?ref=113263}.
\section*{Data Availability Statement}
The data that support the findings of this study are available from the corresponding author upon reasonable request.
\bibliographystyle{asmems4}
\bibliography{references_tmp}
\end{document}